\documentclass[aps,pre,twocolumn,superscriptaddress,nofootinbib,floatfix]{revtex4-2}
\usepackage{amsmath,amssymb,graphicx,bm,booktabs,xcolor}
\usepackage[colorlinks=true,linkcolor=blue,citecolor=blue,urlcolor=blue]{hyperref}
\usepackage{microtype}

\graphicspath{{versions/v0.80/figs/}}

\begin{document}

\title{Stability of solitary waves in the generalized massive Thirring model}

\author{Laurence A. Jacobs}
\affiliation{University of Zurich, Zurich, Switzerland}
\affiliation{Center for Complexity Sciences, National University of Mexico, Mexico City, Mexico}

\author{Avinash Khare}
\affiliation{Physics Department, Savitribai Phule Pune University, Pune 411007, India}

\author{Fred Cooper}
\affiliation{Santa Fe Institute, Santa Fe, NM 87501, USA}
\affiliation{Theoretical Division and Center for Nonlinear Studies, Los Alamos National Laboratory, Los Alamos, NM 87545, USA}

\date{\today}
%~ draft \textbf{\textcolor{red}{v0.80}}}

\begin{abstract}
We determine the linear spectrum of the solitary waves of the nonlinear Dirac equation in $1+1$ dimensions with the generalized vector--vector (massive Thirring) self-interaction $(j_\mu j^\mu)^{(\kappa+1)/2}$, where $j^\mu=\bar\psi\gamma^\mu\psi$. Unlike those of the scalar (Soler) model, these waves exist on the whole gap $-m<\omega<m$, and we treat the two branches, $0<\omega<m$ and $-m<\omega<0$, separately. We give the charge and the energy in closed form, in terms of hypergeometric functions, on both branches, and compute the spectrum with the SLAC derivative on grids with an odd number of sites and a box-size sweep, for $0.05\le\kappa\le5$, at 178 points of the $(\kappa,\omega)$ plane. For $\omega>0$ the picture parallels the scalar model. For $0.05\le\kappa\le2$ the closed form gives $dQ/d\omega<0$ on the whole positive branch, no wave carries a real unstable eigenvalue, and the waves are spectrally stable at every scanned frequency $0<\omega<m$ except at small $\kappa$ and small $\omega$, where a weak oscillatory instability (growth rate below $0.017\,m$) appears inside the gap, in narrow bands of frequency for $0.075\le\kappa\le0.35$ and $\omega\le0.05\,m$. For $\kappa>2$ the waves are stable for $0<\omega<\omega_c(\kappa)$, the single zero of $dQ/d\omega$, and carry one real unstable eigenvalue on $(\omega_c,m)$. A real eigenvalue is present exactly where $dQ/d\omega>0$, and the lattice locates its onset at the closed-form $\omega_c$ to $10^{-6}$ from $\kappa=2.2$ to $5$. The two ends of $\omega_c$ follow from the charge: $m-\omega_c=2(\kappa-2)\,m$ as $\kappa\to2^+$, from $Q=Q_c[1+\frac18(1-\omega/m)]$ at $\kappa=2$, and $\omega_c=\pi m/(2\kappa^2)$ as $\kappa\to\infty$, so the stable window narrows but never closes. As $\omega\to m$ from below, the unstable eigenvalue approaches its nonlinear Schr\"odinger (NLS) value, $\lambda/(m-\omega)\to2.902$ against $2.905$ at $\kappa=3$. For $\kappa\le2$ every wave is bound, $E<mQ$. For $\kappa>2$, $E/Q$ is largest exactly at $\omega_c$, and the waves are bound below a frequency $\omega_b(\kappa)$, which crosses $\omega=0$ at $\kappa=2.504$ and tends to $-0.689158\,m$ as $\kappa\to\infty$; no bound wave carries the real instability, but the stable waves on $(\max(\omega_b,0),\omega_c)$ are unbound, and the bound waves of the small-$\kappa$ window are unstable, so that binding is neither sufficient nor necessary for stability even on this branch. At $\kappa=2$, initial data that collapse in NLS do not collapse: with charge in the range of the positive branch they settle onto a breathing solitary wave, and above it they disperse. The negative branch is different. There $dQ/d\omega<0$ throughout, yet two instabilities appear. A real eigenvalue appears where the energy changes sign, at every scanned point with $E<0$ for $\kappa\le0.75$, and close to $\omega=-m$ at $\kappa=2$, $3$, $4$ and $5$, where it is resolved only after a lattice splitting of the translation mode is removed by comparing waves centered on a site and on a bond. A complex quartet, box-independent to $L=320$, appears at every $\kappa$ from $0.05$ to $0.6$ and from $1.75$ to $5$, whose growth rate falls roughly as $|\kappa-1|^3$ toward the integrable point $\kappa=1$; it is present in bound and unbound waves alike, so binding is neither sufficient nor necessary for stability. The massive Thirring waves, $\kappa=1$, are the only stable case we can establish on that branch, and stability in a band of width about $0.1$ around $\kappa=1$ is not settled.
\end{abstract}

\maketitle

\section{Introduction}
\label{sec:intro}

The nonlinear Dirac equation (NLDE) was introduced by Ivanenko \cite{Ivanenko1938} as a classical model of an extended fermion: a spinor field with a self-interaction, whose localized solutions oscillate in time at a frequency $\omega$ inside the mass gap. Two self-interactions have been studied most. The scalar--scalar one, $(\bar\psi\psi)^{\kappa+1}$, is the Soler model \cite{Soler1970}, the classical Gross--Neveu model at $\kappa=1$ \cite{GrossNeveu1974}. The vector--vector one, $(j_\mu j^\mu)^{(\kappa+1)/2}$ with $j^\mu=\bar\psi\gamma^\mu\psi$, is the massive Thirring model at $\kappa=1$ \cite{Thirring1958}, which is integrable \cite{Mikhailov1976,KuznetsovMikhailov1977,KaupNewell1977}. This paper is about the second.

Nonlinear Dirac equations are not only models of extended particles. They describe the envelope of waves in systems whose linear excitations have a Dirac dispersion, and such systems are now common: graphene and other two-dimensional materials \cite{GeimNovoselov2007,Mak2010}, Bose--Einstein condensates in honeycomb optical lattices \cite{Wu2007} and with synthetic spin--orbit coupling \cite{Dalibard2011}, and light in honeycomb photonic lattices \cite{Peleg2007,AblowitzZhu2010}. In one dimension the coupled-mode equations for the forward and backward waves in a fiber Bragg grating are a nonlinear Dirac system of the massive Thirring type, and their solitary waves are the gap solitons of nonlinear optics \cite{AcevesWabnitz1989,deSterkeSipe1994,deSterke1996}. Models of the Gross--Neveu type describe the solitons of conducting polymers \cite{CampbellBishop1981,CampbellBishop1982}, and exact solitary waves of the scalar model were found early \cite{LeeKuoGavrielides1975}. Families that combine the two interactions have been introduced recently \cite{KhareAnnals2026,Khare2026SSVV}. In each of these settings, whether a solitary wave survives small perturbations decides whether it can be observed.

For the vector interaction the solitary waves are known in closed form for every power $\kappa$ \cite{Cooper2010}. That paper generalized the massive Thirring model to arbitrary $\kappa$ and gave the waves, their charge and their energy on the positive branch, $0<\omega<m$. Unlike those of the scalar model, the vector waves also exist for $-m<\omega<0$, a branch with no scalar counterpart, on which the energy density has no definite sign. What is known about their stability is local in the parameters, and most of the rigorous work concerns the scalar model, reviewed in Ref.~\cite{CuevasMaraver2018}. At $\kappa=1$, the integrable massive Thirring model, the vector waves are orbitally stable \cite{PelinovskyShimabukuro2014,Contreras2016}. Real eigenvalues can bifurcate from the origin only where $dQ/d\omega=0$, the Vakhitov--Kolokolov (V--K) condition \cite{Vakhitov1973}, or where the energy vanishes; Ref.~\cite{Berkolaiko2015} proved this for self-interacting spinor fields and computed the spectrum of the generalized massive Thirring model on the whole gap at $\kappa=\frac12$, $1$, $2$ and $3$ (charge-subcritical, integrable, charge-critical and charge-supercritical).

On the positive branch, for $\kappa>2$ the small-amplitude waves, $\omega\to m$, are expected to be linearly unstable, as their NLS limits are; Ref.~\cite{Berkolaiko2015} states this for the generalized massive Thirring model, citing the proof for the scalar interaction \cite{CGG2014}. For $0<\kappa<2$ it cites Ref.~\cite{BoussaidComech2016} for spectral stability in the nonrelativistic limit. That paper, and the later proof of spectral stability of the small-amplitude waves \cite{Boussaid2019}, which in one dimension covers $1<\kappa\le2$, treat the scalar (Soler) nonlinearity; we are not aware of a proof for the vector interaction. These results concern $\omega$ close to $m$; they say nothing about the rest of the branch, and in particular not about small $\omega$, where we find a weak instability at small $\kappa$. At $\kappa=3$ Ref.~\cite{Berkolaiko2015} found the V--K instability near $\omega=m$, and Comech's computations place the V--K interval at $\kappa=10$ on $(0.02\,m,m)$ \cite{ComechPC}.

On the negative branch, where the V--K condition is never met, Ref.~\cite{Berkolaiko2015} found for every $\kappa\ne1$ it computed a real pair born at the zero of the energy and present below it, toward $\omega=-m$; at the integrable point there is none. A stability diagram over the whole $(\kappa,\omega)$ plane, including the negative branch, is not available.

The obstacle has been numerical. The linearized operator is not self-adjoint, its continuous spectrum covers the imaginary axis above $m-|\omega|$ in two overlapping branches, and a discretization that represents it imperfectly produces eigenvalues with nonzero real parts that do not survive the continuum limit. In a companion paper on the scalar model \cite{CJK2026SS}, following the method introduced for the complementary generalized ABS model \cite{JacobsKhare2026cABSstab}, we identified three sources of such eigenvalues, the doubler of the symmetric difference, the non-Hermiticity of a chirally symmetric undoubling, and the collisions of box modes, and removed each with the SLAC derivative on grids with an odd number of sites and a box-size sweep. Here we apply that method to the vector model.

On the positive branch the picture parallels the scalar model. For $0.05\le\kappa\le2$ the waves are spectrally stable at every scanned frequency, with one exception: a weak oscillatory instability inside the gap, in narrow bands of frequency for $0.075\le\kappa\le0.35$ and $\omega\le0.05\,m$. For $\kappa>2$ they are stable below $\omega_c(\kappa)$, the zero of $dQ/d\omega$, and carry a real unstable eigenvalue above it; the lattice onset agrees with the closed-form $\omega_c$ to $10^{-6}$. Both ends of $\omega_c(\kappa)$ follow from the charge: it leaves $m$ linearly at $\kappa=2$, seven times faster than for the scalar model, and tends to zero as $\pi m/(2\kappa^2)$ as $\kappa\to\infty$, so the stable window never closes. As $\omega\to m$ the unstable eigenvalue approaches its NLS value. For $\kappa\le2$ every wave is bound; for $\kappa>2$ the binding frequency $\omega_b$, where $E=mQ$, falls below $\omega_c$, crosses $\omega=0$ at $\kappa=2.504$, and tends to $-0.689158\,m$ as $\kappa\to\infty$, so that bound waves never carry the real instability, while the stable waves above $\omega_b$ are unbound. Binding is nonetheless not sufficient for stability on this branch either: the waves of the small-$\kappa$ window are bound.

On the negative branch $dQ/d\omega<0$ everywhere, and the V--K mechanism plays no role. Two other instabilities appear: a real eigenvalue where the energy changes sign, for $\kappa\le0.75$ and close to $-m$ for $2\le\kappa\le5$, and a box-independent complex quartet at every $\kappa$ we scanned except near the integrable point, with a growth rate that falls steeply toward $\kappa=1$. Bound and unbound waves carry it alike, so on this branch binding decides nothing. The massive Thirring waves, $\kappa=1$, are the only stable case we can establish there.

The paper is organized as follows. Section~\ref{sec:model} gives the solitary waves, their charge and their energy, first on the positive branch and then on the negative one; the closed forms of the charge and the energy, and the waves for $-m<\omega<0$, are derived in Appendix~\ref{app:closed}. Section~\ref{sec:method} describes the linearization, the choice of lattice derivative, the treatment of the finite box, the protocol, and the tests of its reliability. Section~\ref{sec:pos} gives the spectrum for $\omega>0$, including binding, and Sec.~\ref{sec:neg} for $\omega<0$. Section~\ref{sec:dynamics} turns to the nonlinear dynamics. Section~\ref{sec:known} compares with the literature and lists what is exact, what is numerical, and what is not addressed. Section~\ref{sec:conclusions} states the conclusions.

\section{Model and solitary waves}
\label{sec:model}

With $\gamma^0=\sigma_3$, $\gamma^1=i\sigma_1$, $\bar\psi=\psi^\dagger\gamma^0$ and $j^\mu=\bar\psi\gamma^\mu\psi$, the Lagrangian is
\begin{equation}
\mathcal L=\bar\psi(i\gamma^\mu\partial_\mu-m)\psi+\frac{g^2}{\kappa+1}(j_\mu j^\mu)^{(\kappa+1)/2},\qquad\kappa>0,
\label{eq:L}
\end{equation}
and the charge $Q=\int dx\,\psi^\dagger\psi$ and the energy are conserved. We set $m=g=1$ where convenient. For $\psi=e^{-i\omega t}R(x)(\cos\theta,\sin\theta)$ the current has $j^1=0$ and $j_\mu j^\mu=R^4$.

\subsection{Positive frequencies}
\label{sec:modelpos}

For $0<\omega<m$ the solitary waves are given \cite{Cooper2010} in terms of the two constants
\begin{equation}
\beta=\sqrt{m^2-\omega^2},\qquad \alpha^2=\frac{m-\omega}{m+\omega},
\label{eq:alphabeta}
\end{equation}
by
\begin{equation}
\tan\theta=\alpha\tanh(\kappa\beta x),
\label{eq:theta}
\end{equation}
so that $\kappa\beta$ is the inverse width of the wave and $\alpha$ is the value of $\tan\theta$ as $x\to\infty$, and
\begin{equation}
R^{2\kappa}=\frac{(\kappa+1)(m\cos2\theta-\omega)}{g^2},
\label{eq:R2}
\end{equation}
with $m\cos2\theta-\omega$ evaluated through the identity $m\cos2\theta-\omega=2m\alpha^2{\rm sech}^2(\kappa\beta x)/[(1+\tan^2\theta)(1+\alpha^2)]$, which keeps full precision in the tails.

\paragraph*{Charge and energy.} With $H_2\equiv\int dx\,\bar\psi\psi$, $y=\tan\theta/\alpha$ and $\mathcal C=\frac{2}{\kappa\beta}[(\kappa+1)(m-\omega)/g^2]^{1/\kappa}$ \cite{Cooper2010},
\begin{equation}
\begin{aligned}
Q&=\mathcal C\int_0^1\!dy\,\frac{(1-y^2)^{1/\kappa-1}}{(1+\alpha^2y^2)^{1/\kappa}}\equiv\mathcal C\,I,\\
H_2&=\mathcal C\int_0^1\!dy\,\frac{(1-\alpha^2y^2)(1-y^2)^{1/\kappa-1}}{(1+\alpha^2y^2)^{1+1/\kappa}}\equiv\mathcal C\,K,
\end{aligned}
\label{eq:Q}
\end{equation}
and the energy is
\begin{equation}
E=\kappa\,mH_2+(1-\kappa)\,\omega Q,
\label{eq:E}
\end{equation}
with $dE/d\omega=\omega\,dQ/d\omega$ along the family. Both integrals have closed forms. For $0<\omega<m$, with $z=(1-\omega/m)/2\in(0,\frac12)$, $c=(\kappa+2)/2\kappa$ and $F_\pm={}_2F_1(\tfrac12,\pm\tfrac12;c;z)$,
\begin{equation}
\begin{aligned}
I&=\tfrac12 B\big(\tfrac12,\tfrac1\kappa\big)\sqrt{\tfrac{1+\omega/m}{2}}\,F_+,\\
K&=\tfrac12 B\big(\tfrac12,\tfrac1\kappa\big)\sqrt{\tfrac{1+\omega/m}{2}}\,(2F_--F_+),
\end{aligned}
\label{eq:hyp}
\end{equation}
derived in Appendix~\ref{app:closed}; they agree with numerical integration of Eq.~\eqref{eq:Q} to 30 digits. At $\kappa=1$ they give the massive Thirring values $Q=4\arctan\alpha=2\arccos(\omega/m)$ and $E=2\beta$.

\paragraph*{The energy density.} The vanishing of $T^{11}$ for a stationary wave gives $\mathcal L_I=m\bar\psi\psi-\omega\psi^\dagger\psi$, and the field equation gives $\bar\psi\,i\gamma^1\partial_1\psi=-\kappa\mathcal L_I$; together they make the energy density equal to $\kappa\mathcal L_I+\omega\psi^\dagger\psi$ at every point. Since $\mathcal L_I\ge0$, the density, and $E$, are positive for $\omega>0$, and the energy-vanishing mechanism for real eigenvalues \cite{Berkolaiko2015} plays no role on this branch.

\paragraph*{Near the edge of the gap.} As $\omega\to m$ the waves approach the soliton of the NLS equation $i\phi_t=-\phi_{xx}/2m-g^2|\phi|^{2\kappa}\phi$ with frequency $m-\omega$, the same limit as for the scalar model. At $\kappa=2$ the NLS is $L^2$-critical (the charge-critical case; $\kappa>2$ is charge-supercritical \cite{Berkolaiko2015}), with critical charge $Q_c=\pi\sqrt3/(2\sqrt2\,g\sqrt m)=1.92382$ ($m=g=1$) \cite{Weinstein1983,Glassey1977}. Expanding Eq.~\eqref{eq:Q} at $\kappa=2$ in $\epsilon=1-\omega/m$, $\alpha^2\simeq\epsilon/2$, $\mathcal C=\sqrt{3/2}\,(1+\epsilon/4)$ and $I=\frac\pi2(1-\frac14\alpha^2)=\frac\pi2(1-\frac18\epsilon)$ to first order, so that
\begin{equation}
Q=Q_c\left[1+\tfrac18\,(1-\omega/m)\right]+O\big((1-\omega/m)^2\big)\qquad(\kappa=2),
\label{eq:Qk2}
\end{equation}
which the closed form reproduces to $10^{-10}$. The correction is seven times smaller than in the scalar model, where the coefficient is $7/8$ \cite{CJK2026SS}. At $\kappa=2$ the charge rises monotonically from $Q_c$ at the edge to $1.180\,Q_c$ at $\omega=0$.

\subsection{Negative frequencies}
\label{sec:modelneg}

The same family continues to $-m<\omega<0$. The derivation of Ref.~\cite{Cooper2010} does not use the sign of $\omega$, and Eqs.~\eqref{eq:alphabeta} to \eqref{eq:hyp} continue to the whole gap (Appendix~\ref{app:closed}). The constant $\beta=\sqrt{m^2-\omega^2}$ is unchanged, while $\alpha$ becomes larger than $1$; for $\omega=-|\omega|$ we write it as
\begin{equation}
\hat\alpha^2=\frac{m+|\omega|}{m-|\omega|}>1 .
\label{eq:alphahat}
\end{equation}
Written out with $\hat\alpha$, $C=\cosh(2\kappa\beta x)$ and $y=\tanh(\kappa\beta x)$,
\begin{equation}
\begin{aligned}
\tan\theta&=\hat\alpha\,y,\qquad \cos2\theta=\frac{m-|\omega|\,C}{m\,C-|\omega|},\\
R^{2\kappa}&=\frac{(\kappa+1)\beta^2}{g^2\,(m\,C-|\omega|)}=\frac{(\kappa+1)(m+|\omega|)(1-y^2)}{g^2\,(1+\hat\alpha^2y^2)}.
\end{aligned}
\label{eq:neg}
\end{equation}
The angle passes $\pi/4$ on its way to $\arctan\hat\alpha$, so the scalar density $\bar\psi\psi=R^2\cos2\theta$ is positive in the core and negative in the tails, where $\cos2\theta\to-|\omega|/m$. The charge and the energy are the same functions as on the positive branch, Eqs.~\eqref{eq:E} and \eqref{eq:hyp} continued to $\omega<0$ (Appendix~\ref{app:closed}); written out for $\omega=-|\omega|$ they read as follows. To keep the two branches apart we write the argument as $z_1=(1+|\omega|/m)/2\in(\frac12,1)$, which is $z$ continued to $\omega<0$, and $\bar F_\pm={}_2F_1(\tfrac12,\pm\tfrac12;c;z_1)$, with $c$ as before and $\mathcal C=\frac{2}{\kappa\beta}[(\kappa+1)(m+|\omega|)/g^2]^{1/\kappa}$:
\begin{equation}
\begin{aligned}
Q&=\tfrac12\,\mathcal C\,B\big(\tfrac12,\tfrac1\kappa\big)\sqrt{\tfrac{1-|\omega|/m}{2}}\,\bar F_+,\\
H_2&=\tfrac12\,\mathcal C\,B\big(\tfrac12,\tfrac1\kappa\big)\sqrt{\tfrac{1-|\omega|/m}{2}}\,(2\bar F_--\bar F_+),\\
E&=\kappa\,mH_2-(1-\kappa)\,|\omega|\,Q.
\end{aligned}
\label{eq:hypneg}
\end{equation}
They agree with numerical integration of Eq.~\eqref{eq:Q} with $\alpha$ replaced by $\hat\alpha$ of Eq.~\eqref{eq:alphahat}. The term $-(1-\kappa)|\omega|Q$ in the energy is negative for $\kappa<1$. At $\kappa=2$ the charge keeps rising, to infinity as $\omega\to-m$.

\begin{figure*}[t]
\includegraphics[width=\textwidth]{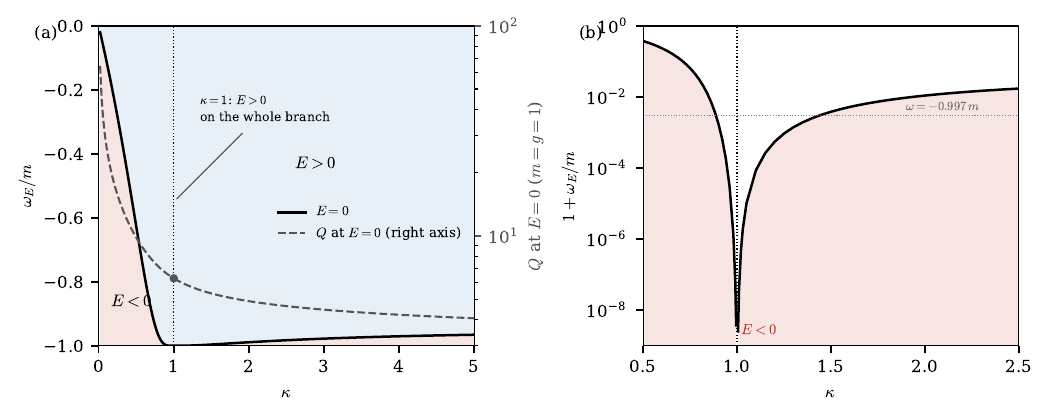}
\caption{The zero of the energy on the negative branch, from the closed form ($m=g=1$). (a) $\omega_E$ against $\kappa$ (solid), on the negative branch only: $E<0$ below the curve, toward $\omega=-m$, and $E>0$ above it. Dashed, right axis: the charge at $E=0$, which tends to $2\pi$ (dot) as $\kappa\to1$. At $\kappa=1$ (dotted) there is no zero. (b) The distance of $\omega_E$ from $-m$ near the massive Thirring point; $E<0$ in the shaded region. Dotted: $\omega=-0.997\,m$.}
\label{fig:omegaE}
\end{figure*}

\paragraph*{The energy can vanish.} For $\omega<0$ the energy density $\kappa\mathcal L_I-|\omega|\psi^\dagger\psi$ has no definite sign, and $E$ can vanish and change sign on this branch only. We denote by $\omega_E(\kappa)$ the frequency at which $E=0$. The closed form gives exactly one such zero for every $\kappa\ne1$ from $0.02$ to $5$ (Fig.~\ref{fig:omegaE}); $E>0$ for $\omega_E<\omega<0$ and $E<0$ for $-m<\omega<\omega_E$. At small $\kappa$, $\omega_E$ is close to $-\kappa m$: $\omega_E=-0.0202$ at $\kappa=0.02$, $-0.0513$ at $0.05$, $-0.1051$ at $0.1$, $-0.2208$ at $0.2$, $-0.3472$ at $0.3$, $-0.6256$ at $0.5$, $-0.7660$ at $0.6$, $-0.9359$ at $0.75$, $-0.990$ at $0.85$. As $\kappa\to1$ it approaches $-m$ steeply from either side. From below, $1-|\omega_E|/m=1.8\times10^{-3}$ at $\kappa=0.9$ and $7\times10^{-8}$ at $0.99$. For $\kappa>1$ it stays close to $-m$: $1-|\omega_E|/m=4\times10^{-8}$ at $\kappa=1.01$ and $1.4\times10^{-3}$ at $1.3$, and $\omega_E=-0.9962$ at $\kappa=1.5$, $-0.989$ at $2$, $-0.978$ at $3$, $-0.966$ at $5$. For $0.9\le\kappa\le1.42$ it thus lies below $-0.997\,m$. At $\kappa=1$ there is none: $E=2\beta>0$ on the whole branch. The charge at the zero, $Q(\omega_E)$, falls from $64.5$ at $\kappa=0.02$ to $4.06$ at $\kappa=5$ ($m=g=1$) and tends to $2\pi$, the massive Thirring charge at $\omega=-m$, as $\kappa\to1$. Since $Q>0$, $E/Q$ has the sign of $E$.

\section{Method}
\label{sec:method}

\subsection{Linearization}

With $\psi=e^{-i\omega t}(\psi_0+\delta)$ and $Y=(\mathrm{Re}\,\delta u,\mathrm{Re}\,\delta v,\mathrm{Im}\,\delta u,\mathrm{Im}\,\delta v)$, the linearized equation is $\partial_tY=JY$, with
\begin{equation}
J=\begin{pmatrix}0&\mathbb{I}\\-\mathbb{I}&0\end{pmatrix}\begin{pmatrix}L_r&0\\0&L_i\end{pmatrix},\qquad
L_{r,i}=H_D-\omega-\sigma_3\mathsf M_{r,i},
\label{eq:J}
\end{equation}
where $H_D=\begin{pmatrix}m&\partial_x\\-\partial_x&-m\end{pmatrix}$ and $\mathbb{I}$ is the $2\times2$ unit matrix. The real symmetric operators $L_r$ and $L_i$ act on the real and on the imaginary part of $\delta$, and together are proportional to the second variation of $E-\omega Q$ at the solitary wave. $J$ is the product of the symplectic matrix and this symmetric operator, which makes the linearized dynamics Hamiltonian; $J$ itself is not symmetric, and its eigenvalues need not be imaginary. Its spectrum is symmetric under $\lambda\to-\lambda$ and $\lambda\to\bar\lambda$, so an instability is either a real pair or a complex quartet. The generalized kernel, from the phase and translation symmetries, has dimension four. The pointwise Jacobian of the vector nonlinearity at a real spinor $(u,v)$, with $j^0=u^2+v^2$, enters through
\begin{align}
\mathsf M_r&=\begin{pmatrix} 2u^2A+B & 2uvA\\ -2uvA & -2v^2A-B\end{pmatrix},\nonumber\\
\mathsf M_i&=\begin{pmatrix} -2v^2C+B & 2uvC\\ -2uvC & 2u^2C-B\end{pmatrix},\nonumber\\
A&=g^2\kappa\,(j^0)^{\kappa-1},\quad B=g^2(j^0)^\kappa,\quad C=g^2(j^0)^{\kappa-1},
\label{eq:DN}
\end{align}
the special case $c_S=0$ of the general form of Ref.~\cite{JacobsKhare2026cABSstab}. Far from the wave $J$ reduces to the free operator, whose spectrum is the imaginary axis with $|{\rm Im}\,\lambda|\ge m-|\omega|$, in two branches, $\pm i(E_k-\omega)$ and $\pm i(E_k+\omega)$ with $E_k=\sqrt{k^2+m^2}$. The branches overlap for $|{\rm Im}\,\lambda|\ge m+|\omega|$, and the points $\pm i(m+|\omega|)$ are thresholds embedded in the continuous spectrum. An eigenvalue with $|{\rm Im}\,\lambda|<m-|\omega|$ lies inside the gap, below both branches. The modes of the two branches have opposite Krein signature, which is what allows them, on a finite box, to collide and leave the axis (Sec.~\ref{sec:box}).

\subsection{The lattice derivative}
\label{sec:derivative}

On a periodic grid $x_j=ja$, $j=1,\dots,n$, $L=na$, the derivative in $H_D$ must be discretized, and the choice decides whether the spectrum of $J$ carries stability information at all. The Nielsen--Ninomiya theorem \cite{Nielsen1981} limits the choice: a lattice derivative cannot be at once local, Hermitian, chirally symmetric and free of doublers. Each of the four discretizations available gives up one of these properties, and the stability problem exposes each loss \cite{CJK2026SS,JacobsKhare2026cABSstab}. The symmetric difference, the default of a finite-difference code, keeps locality, Hermiticity and chiral symmetry and gives up the absence of doublers: it has a second low-energy species at the edge of the Brillouin zone, $k=\pi/a$. Its doubler sector is the continuum stability operator in the reflected background $\psi_0(-x)$, which is not a solution, and it produces real eigenvalues that do not vanish as $a\to0$ and mark stable waves as unstable \cite{CJK2026SS}. Wilson's term \cite{Wilson1977} gives up chiral symmetry: it removes the doubler by giving it a mass of order $1/a$, but it breaks chiral symmetry at $O(a)$, moves the physical eigenvalues by $O(a)$, and splits the generalized kernel; an $O(a^3)$ variant converges, but slowly. The chiral disordered derivative \cite{Jacobs1983,Jacobs2026CDF} gives up Hermiticity: it lifts the doublers through a purely imaginary self-energy, which makes $J$ non-Hermitian, and in a real-time problem an imaginary mass is indistinguishable from a growth rate, so the spectrum loses its stability content. The SLAC derivative \cite{DWY1976}, exact multiplication by $ik$ on the discrete Fourier modes, gives up locality, which costs nothing in a dense diagonalization and, in a matrix-free solver, is handled by the fast Fourier transform. It keeps everything else: it reproduces the continuum dispersion up to the cutoff, has no doubler and no mass term, is Hermitian, and keeps chiral symmetry. The number of sites must be odd: with an even number the Nyquist mode $k=\pi/a$ is its own reflection, $ik$ cannot be assigned to it, and a doubler mode survives, with real eigenvalues that carry all of their weight at the cutoff \cite{CJK2026SS}. Every point of the scan uses the SLAC derivative on a grid with an odd number of sites.

\subsection{The finite box}
\label{sec:box}

On a box the continuous spectrum becomes a discrete set of modes, spaced by about $2\pi/L$ in $k$. Where the two branches overlap, a mode of one branch and a mode of the other can come close; since their Krein signatures are opposite, they can collide and leave the imaginary axis as a complex quartet whose real part falls as $1/L$. A physical oscillatory instability is also a complex quartet, and the two are distinguished only by following the mode as the box grows. We therefore compute every point at $L$ and $2L$, and follow complex eigenvalues that are not clearly box-independent to larger boxes. Dense diagonalization of the $4n\times4n$ matrix $J$ is practical to $n\simeq3200$. Beyond that we apply the SLAC operator by fast Fourier transform and obtain the eigenvalues nearest a chosen complex shift by shift-invert Arnoldi iteration, with GMRES preconditioned by a sparse factorization of a local operator \cite{CJK2026SS}. The shift is placed off the imaginary axis, at a real part comparable to the one sought, because on a large box the collided box modes crowd the axis. It is not placed on the eigenvalue itself, where the shifted operator is nearly singular: to follow a known eigenvalue $\lambda$ we use the two shifts $\lambda+0.02$ and $\lambda+0.05$.

\subsection{Protocol and scan}
\label{sec:protocol}

We use $a=0.1$, or $a=0.05$ where $\kappa\beta>4$, and $a=0.15$ with $L=80$ for the widest waves ($\kappa\le0.1$); the closed-form profile is refined by Newton's method on the lattice equation to residuals below $10^{-11}$. (i) The physical sector is $|\mathrm{Im}\,\lambda|<10$; eigenvectors with more than half of their Fourier weight above $|k|=\pi/2a$ are cutoff modes and are excluded. (ii) The generalized kernel must have dimension four. Fewer zero modes mean that the Jordan blocks of phase and translation have been split by discretization error, which can leave a small real eigenvalue of order $a$, and the point is then repeated at $a/2$; where a small real eigenvalue remains, also at $a/4$. (iii) Every point is computed at box sizes $L$ and $2L$ ($L=40$, $30$ at $a=0.05$, $80$ at $a=0.15$). A real eigenvalue present at both sizes, and at the finest spacing, is an instability. A complex eigenvalue is box-independent if the same mode ($|\Delta\lambda|<0.03$) keeps its real part within 15\%; otherwise it is a finite-volume collision. Selected points are followed to $L=640$ with the matrix-free solver.

The scan covers 84 points with $\omega>0$, at $\kappa=0.05$, $0.1$, $0.2$, $0.5$, $1$, $1.5$, $2$, $2.2$, $2.5$, $3$, $5$, and 94 with $\omega<0$, at $\kappa=0.05$, $0.1$, $0.2$, $0.3$, $0.5$, $0.6$, $0.75$, $1$, $1.5$, $1.75$, $2$, $2.2$, $2.5$, $3$, $4$, $5$, with frequencies on a base grid and at $\pm0.03$ around every closed-form boundary, 178 points in all. At 70 points the kernel was split at the first spacing and the point was repeated at $a/2$; at 23 of these, also at $a/4$. A small real eigenvalue present at $a/2$ was gone at $a/4$ at ten points, all with $dQ/d\omega<0$ and $E>0$; at $\kappa=0.75$, $\omega=-0.9659$, where $E<0$, it remained, unchanged to five digits ($0.05724$). On the finest grid the kernel has dimension four at every point. Close to $\omega=-m$ for $\kappa\ge2$ the waves are wide and the eigenvalues near zero are sensitive to the lattice; there we use the separate protocol of Sec.~\ref{sec:accuracy} (centering). A fine scan of the small-$\kappa$ window of Sec.~\ref{sec:window} adds 96 points at one box size, and a line across $\omega=0$ at $\kappa=0.2$ and $0.3$ adds 34 points at two. A second scan, in steps of $0.0025$ in $\omega$, adds $\kappa=0.075$ and $0.1$ for $0<\omega\le0.06$ and $\kappa=0.05$ and $0.1$ for $-0.02\le\omega\le0$, dense at $L=80$ and $160$ ($a=0.15$), with every eigenvalue inside the gap followed with the matrix-free solver to $L=320$ and to $a=0.075$.

\subsection{Reliability}
\label{sec:accuracy}

Four tests measure how far the lattice eigenvalues are from the continuum ones.

\emph{Lattice spacing.} At $\kappa=3$, $\omega=-0.5$, $L=20$, the leading eigenvalue is $0.2659+2.1687i$ at $a=0.05$ and at $a=0.025$, the same to four digits. The $O(a^3)$ Wilson term gives $0.339$ and $0.293$ for its real part at the same two spacings, still $27\%$ and $10\%$ above the SLAC value; the derivatives with an error in powers of $a$ would need far finer grids to reach the accuracy SLAC has at $a=0.05$. At the points repeated at $a/2$ and $a/4$ the complex eigenvalues agree to the digits printed in Table~\ref{tab:vvq}.

\emph{Box size.} A box-independent quartet keeps its value as the box grows, while finite-volume collisions halve with each doubling. From $L=80$ to $320$ the quartets of Table~\ref{tab:conv} change by at most $4\times10^{-3}$, while the Krein collisions beneath them fall from $0.0169$ to $0.0089$ at $\kappa=3$, $\omega=-0.5$ and from $0.0139$ to $0.0066$ at $\kappa=2$, $\omega=-0.3$.

\emph{Odd grids.} With an even number of sites the Nyquist mode leaves a doubler, with real eigenvalues that carry all of their weight at the cutoff \cite{CJK2026SS}. Every computation in this paper, dense or matrix-free, uses grids with an odd number of sites. The matrix-free runs on large boxes were first made on even grids, with the doubler modes removed by criterion (i); repeated on odd grids they give the same physical eigenvalues to the digits printed (Table~\ref{tab:conv}, the follow-ups for $\omega>0$ in Sec.~\ref{sec:noosc}, the runs near $\kappa=1$ in Sec.~\ref{sec:mt}, and the evolutions of Sec.~\ref{sec:collapse}), except close to $\omega=-m$, where neither grid resolves the eigenvalues near zero at $a=0.05$ (next paragraph).

\emph{Centering.} On the lattice the translation mode is no longer exact: it splits into a pair of eigenvalues near zero, of Peierls--Nabarro type, whose size depends on the spacing and on where the wave sits. A wave centered on a site and one centered on a bond are both stationary, by the reflection symmetry of the periodic grid, and the split pair is real for one and imaginary for the other. A continuum eigenvalue does not depend on the centering. Close to $\omega=-m$ for $\kappa\ge2$ the split pair is large at $a\ge0.05$ and mixes with the real eigenvalue of Sec.~\ref{sec:e0}: at $\kappa=3$, $\omega=-0.9857$, $L=80$, the site-centered wave gives a real pair $0.0271$ at $a=0.067$ and $0.0129$ at $a=0.05$, the bond-centered one a complex quartet, $0.0130\pm0.0177i$ and $0.0080\pm0.0026i$. There we diagonalize $J$ densely for both centerings at $a=0.1$ down to $0.025$ ($L=80$, $n$ up to $3201$), at $a=0.02$ and $0.0167$ at $\kappa=4$ and $5$ ($n$ up to $4801$), and at $L=160$ or $120$ as a box check, and accept a real eigenvalue only if it is the same, within 15\%, for both centerings at the two finest spacings. The split pair falls rapidly with $a$ (at $\kappa=5$, $\omega=-0.9735$: $0.014$ at $a=0.033$, $0.0016$ at $a=0.025$, about $10^{-4}$ at $a=0.02$), and once it is small the two centerings agree to three digits. At $\kappa=3$, $\omega=-0.9737$ and at $\kappa=4$, $\omega=-0.965$, where $E>0$, it is the only pair near zero and vanishes with $a$. The matrix-free solver with real shifts does not resolve these points: its GMRES solves fail to converge when a shift lies close to an eigenvalue near zero.

\emph{The onset of the real instability.} Near $\omega_c$ the real eigenvalue vanishes as $\lambda^2\propto\omega-\omega_c$. We compute it at $a=0.025$, $L=40$, at $\omega_c+0.002$, $+0.006$ and $+0.012$, and the zero of a quadratic fit of $\lambda^2(\omega)$ gives a lattice $\omega_c$ that owes nothing to the charge. Table~\ref{tab:wc} compares it with the zero of $dQ/d\omega$ from the closed form: from $\kappa=2.2$ to $5$ the two agree to $10^{-6}$ or better. Since $dQ/d\omega$ and the spectrum are computed independently, this tests the lattice spectrum and the V--K condition at once.

\section{Positive frequencies}
\label{sec:pos}

\begin{figure}[t]
\includegraphics[width=\columnwidth]{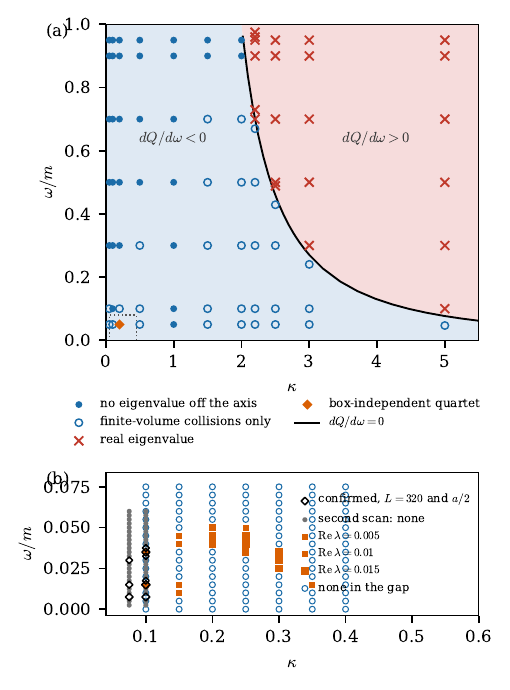}
\caption{$\omega>0$. (a) Spectral verdicts, SLAC on odd grids, boxes $L$ and $2L$. Solid line: $dQ/d\omega=0$ from the closed-form charge; the real instability lies above it (shaded red), and $dQ/d\omega<0$ below it (shaded blue). Open circles: complex eigenvalues whose real part falls with $L$ or which change identity between the two boxes. The dotted rectangle is enlarged in (b). (b) Fine scan of the small-$\kappa$ window at one box size ($L=40$; $L=80$ at $\kappa=0.1$): squares, sized by the growth rate, mark an eigenvalue with ${\rm Re}\,\lambda>0.005$ inside the gap, $|{\rm Im}\,\lambda|<m-\omega$. Diamonds, sized by the growth rate: the quartets of the second scan at $\kappa=0.075$ and $0.1$, confirmed at $L=320$ and at half the spacing (Table~\ref{tab:window}); gray dots: the frequencies of that scan with none.}
\label{fig:mappos}
\end{figure}

Figure~\ref{fig:mappos} shows the verdicts for $\omega>0$. Of the 84 points, 22 carry a real eigenvalue at both box sizes, 31 have no eigenvalue with ${\rm Re}\,\lambda>10^{-3}$, and 30 have complex eigenvalues above $10^{-3}$ that are finite-volume collisions: at 29 the largest real part falls from $L$ to $2L$, and at one it belongs to a different mode at the two sizes. One point, $\kappa=0.2$, $\omega=0.05$, carries a box-independent quartet inside the gap (Sec.~\ref{sec:window}).

\subsection{The real instability}
\label{sec:real}

For $\omega>0$ a real unstable eigenvalue is present exactly where $dQ/d\omega>0$, at every point of the scan. The closed form, Eq.~\eqref{eq:hyp}, gives the sign of $dQ/d\omega$ on the whole positive branch:
\begin{equation}
\frac{dQ}{d\omega}\;
\begin{cases}
<0, & 0<\kappa\le2,\quad 0<\omega<m,\\
<0, & \kappa>2,\quad 0<\omega<\omega_c(\kappa),\\
>0, & \kappa>2,\quad \omega_c(\kappa)<\omega<m.
\end{cases}
\label{eq:sign}
\end{equation}
For $0<\kappa\le2$ there is no zero on the branch (we have evaluated $dQ/d\omega$ from $\kappa=0.01$ to $2$; the largest value of $d\ln Q/d\omega$ on the branch is $-0.13$ at $\kappa=2$, and it becomes more negative as $\kappa$ decreases, roughly as $-1/\kappa$), and no wave on the positive branch carries the real instability. For $\kappa>2$, $dQ/d\omega$ has a single zero, $\omega_c(\kappa)$: the waves on $(0,\omega_c)$ are stable, and those on $(\omega_c,m)$ carry one real unstable eigenvalue. The lattice brackets every closed-form $\omega_c$ within the grid, and its own onset agrees with it to $10^{-6}$ (Table~\ref{tab:wc}). The closed-form value at $\kappa=10$, $\omega_c=0.0170$, agrees with the V--K interval $(0.02,m)$ known from Comech's computations \cite{ComechPC}.

\begin{table*}[t]
\caption{Onset of the real instability for $\omega>0$. Closed form: zero of $dQ/d\omega$; a real eigenvalue is present on $\omega_c<\omega<m$. Scan: the two scan frequencies bracketing the onset, the one below without and the one above with a real eigenvalue, followed by that eigenvalue ($L=80$). Lattice onset: zero of a quadratic fit of $\lambda^2(\omega)$ at $a=0.025$, $L=40$ (Sec.~\ref{sec:accuracy}). $^a$Next point, $0.7296$: $0.0680$.}
\label{tab:wc}
\begin{ruledtabular}
\begin{tabular}{lcccc}
$\kappa$ & $\omega_c/m$, closed form & scan: $\omega/m$ & $\omega_c/m$, lattice onset & difference \\
\hline
2.2 & 0.699614 & 0.6696 / 0.7000: 0.0085$^a$ & 0.699613 & $-9\times10^{-7}$ \\
2.5 & 0.458864 & 0.4289 / 0.4889: 0.1499 & 0.458864 & $+2\times10^{-7}$ \\
3 & 0.270310 & 0.2403 / 0.3000: 0.2515 & 0.270310 & $+3\times10^{-7}$ \\
5 & 0.076713 & 0.0467 / 0.1000: 0.5025 & 0.076713 & $+3\times10^{-8}$ \\
10 & 0.0170 & -- & -- & -- \\
100 & $1.58\times10^{-4}$ & -- & -- & -- \\
\end{tabular}
\end{ruledtabular}
\end{table*}

\begin{figure*}[t]
\includegraphics[width=\textwidth]{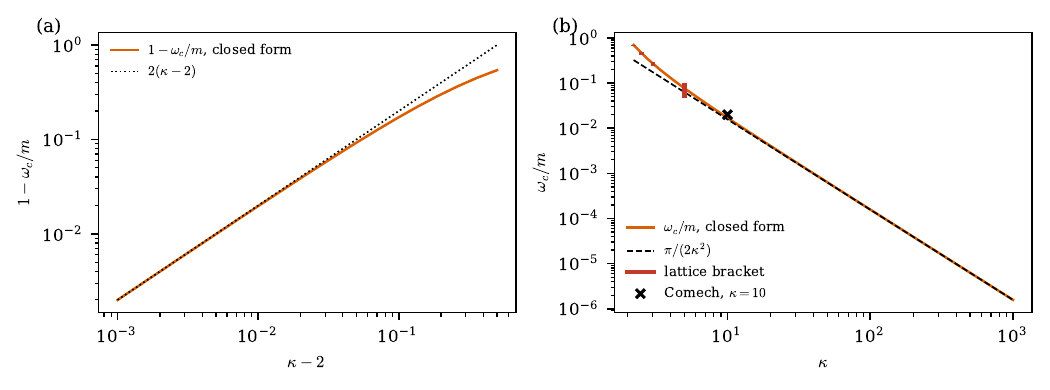}
\caption{Onset of the real instability for $\omega>0$, from the closed-form charge. (a) $1-\omega_c/m$ against $\kappa-2$, with Eq.~\eqref{eq:wck2}. (b) $\omega_c/m$ against $\kappa$, with Eq.~\eqref{eq:wcinf}, the lattice brackets of Table~\ref{tab:wc}, and the V--K value at $\kappa=10$ of Ref.~\cite{ComechPC}.}
\label{fig:wc}
\end{figure*}

\paragraph*{Both ends of $\omega_c(\kappa)$.} Near $\kappa=2$ the charge behaves as $Q\propto\epsilon^{(2-\kappa)/2\kappa}[1+b(\kappa)\epsilon]$ with $\epsilon=1-\omega/m$ and, from Eq.~\eqref{eq:Qk2}, $b(2)=1/8$; the zero of $d\ln Q/d\epsilon$ gives
\begin{equation}
m-\omega_c=\frac{\kappa-2}{2\kappa\,b(\kappa)}\,m=2(\kappa-2)\,m+O\big((\kappa-2)^2\big),
\label{eq:wck2}
\end{equation}
which the closed form confirms ($(m-\omega_c)/[2(\kappa-2)m]=0.9984$, $0.9840$, $0.9685$ at $\kappa=2.001$, $2.01$, $2.02$). The interval opens seven times faster than in the scalar model, where the slope is $2/7$ \cite{CJK2026SS}. At large $\kappa$ the endpoint argument of Ref.~\cite{CJK2026SS} gives $Q\to1/\beta$, whose minimum lies at $\omega=0$, so $\omega_c\to0$. The closed form, Eq.~\eqref{eq:hyp}, gives the rate: $\kappa^2\,d\ln Q/d\omega$ at $\omega=0$ tends to $-\pi/2$ (to 12 digits, from its values at $\kappa=10^6$ and $5\times10^5$), and $d^2\ln Q/d\omega^2\to1$ there, so
\begin{equation}
\omega_c=\frac{\pi m}{2\kappa^2}+O(\kappa^{-3}),
\label{eq:wcinf}
\end{equation}
which gives $1.571\times10^{-6}$ at $\kappa=1000$, against $1.572\times10^{-6}$ from the full closed form (Fig.~\ref{fig:wc}). We have not derived the coefficient $\pi/2$ analytically. Since $dQ/d\omega<0$ at $\omega=0$ for every finite $\kappa$, $\omega_c$ never reaches zero: the stable window $(0,\omega_c)$ narrows as $\kappa^{-2}$ but never closes.

\subsection{Near the edge of the gap}
\label{sec:nr}

\begin{figure*}[t]
\includegraphics[width=\textwidth]{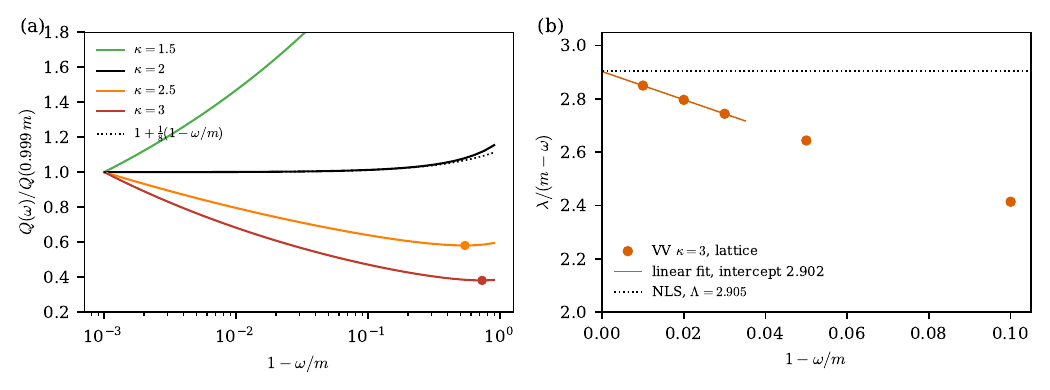}
\caption{Near the edge of the gap. (a) Charge from the closed form, normalized at $\omega=0.999\,m$, for $\kappa=1.5$, $2$, $2.5$, $3$. Dots: $\omega_c$. Dotted: Eq.~\eqref{eq:Qk2}. (b) Real eigenvalue divided by $m-\omega$ at $\kappa=3$ (lattice), with a linear fit over $\omega\ge0.97$ and the NLS value.}
\label{fig:threshold}
\end{figure*}

As $\omega\to m$ the real eigenvalue scales with the NLS frequency, $\lambda\simeq(m-\omega)\Lambda(\kappa)$, with $\Lambda(3)=2.905$ for the NLS soliton. We follow it at $\kappa=3$, where the lattice gives $\lambda/(m-\omega)=2.41$, $2.64$, $2.74$, $2.80$, $2.85$ at $\omega=0.9$, $0.95$, $0.97$, $0.98$, $0.99$; extrapolated linearly from the last three points to $\omega=m$ it gives $2.902$, within $0.1\%$ of $\Lambda$ (Fig.~\ref{fig:threshold}b). The vector waves approach the NLS limit faster than the scalar ones, as the smaller relativistic correction to the charge, Eq.~\eqref{eq:Qk2}, suggests (Fig.~\ref{fig:threshold}a). For $\kappa\le2$ the waves near the edge are stable at every $\kappa$ of the scan ($\kappa=0.05$, $0.1$, $0.2$, $0.5$, $1$, $1.5$ and $2$), with no eigenvalue off the axis at $\omega=0.9$ and $0.95$.

\subsection{A weak oscillatory instability at small $\kappa$}
\label{sec:window}

At $\kappa=0.2$, $\omega=0.05$ the spectrum has a complex quartet inside the gap, $0.01075+0.8773i$, below the continuum edge $m-\omega=0.95$. It is the same at $a=0.1$ and $0.05$, and at $L=40$, $80$ and $160$, so it is neither a kernel remnant nor a box collision. The fine scan of Fig.~\ref{fig:mappos}(b), at one box size, maps where it lives. At $\kappa=0.2$, $0.25$ and $0.3$ it occupies a narrow band of frequencies, $0.04\le\omega\le0.05$, $0.03\le\omega\le0.05$ and $0.025\le\omega\le0.035$, with a frequency that stays fixed across the band ($0.877$, $0.927$, $0.960$) and a largest growth rate of $0.0144$, $0.0162$ and $0.0152$. At $\kappa=0.15$ the band is weaker (up to $0.0098$). At $\kappa=0.35$ it moves to $0.0125\le\omega\le0.0175$, at frequency $0.980$ and with growth rates up to $0.0116$, the same at $L=40$ and $80$ and at $a=0.05$; at $\kappa=0.4$ there is none from $\omega=0$ to $0.075$.

A second scan, at $\kappa=0.075$ and $0.1$ from $\omega=0.0025$ to $0.06$ in steps of $0.0025$, follows every eigenvalue inside the gap from $L=80$ and $160$ to $L=320$ and to half the spacing. It confirms the instability and resolves its structure (Table~\ref{tab:window}). The instability occupies narrow, separate ranges of frequency, and within each range its frequency stays fixed: at $\kappa=0.1$, $0.946$ at $\omega=0.0075$, $0.853$ at $\omega=0.015$ and $0.0175$, and $0.693$ at $\omega=0.0325$ to $0.0375$ (with growth rates $0.0026$, $0.0065$ and $0.0035$ across that range, $0.0065+0.693i$ at $\omega=0.035$); at $\kappa=0.075$, $0.873$, $0.771$ and $0.617$ at $\omega=0.0075$, $0.015$ and $0.03$ alone. At every other frequency of this scan, including $\omega=0.0025$ and $0.005$, there is none. Every confirmed quartet is the same, to the four digits printed, at $L=160$ and $320$ and at both spacings. At $\kappa=0.05$, $0.5$ and $1$ the main scan finds none at $\omega=0.05$ and $0.1$.

\begin{table}[t]
\caption{$\omega>0$, small $\kappa$: the confirmed quartets of the second scan ($\omega$ from $0.0025$ to $0.06$ in steps of $0.0025$; dense at $L=80$ and $160$, $a=0.15$; matrix-free at $L=320$ and at $a=0.075$). At every frequency not listed there is none.}
\label{tab:window}
\begin{ruledtabular}
\begin{tabular}{ccc}
$\kappa$ & $\omega$ & $\lambda$ \\
\hline
0.075 & 0.0075 & $0.0055+0.873i$ \\
 & 0.015 & $0.0044+0.771i$ \\
 & 0.03 & $0.0034+0.617i$ \\
0.1 & 0.0075 & $0.0059+0.946i$ \\
 & 0.015 & $0.0073+0.853i$ \\
 & 0.0175 & $0.0033+0.854i$ \\
 & 0.0325 & $0.0026+0.693i$ \\
 & 0.035 & $0.0065+0.693i$ \\
 & 0.0375 & $0.0035+0.694i$ \\
\end{tabular}
\end{ruledtabular}
\end{table}

Its growth rates are one to two orders of magnitude below those of the real instability, and the window is the only exception to stability on the positive branch for $\kappa\le2$.

The scalar model has an instability of the same kind in the same region. For $0.05\le\kappa\le0.2$ its waves carry quartets inside the gap at every scanned frequency from $\omega=0.0025$ up to between $0.0125$ and $0.045$, with growth rates up to $0.007$ \cite{CJK2026SS}. For the scalar model, small frequencies had been a disputed part of the gap \cite{Shao2014,Lakoba2018,Aldunate2022}, and one block of its linearized operator has eigenvalues bifurcating into the gap for $\kappa<1$ \cite{Aldunate2025}. The two models differ in where the instability starts: in the scalar model at the lowest frequencies, in the vector model only in bands above $\omega=0.005$.

The window is not special to the pure vector interaction. Adding a scalar term, $\mathcal L_I=(j_\mu j^\mu)^{(\kappa+1)/2}-\frac1q(\bar\psi\psi)^{\kappa+1}$, the interaction of Ref.~\cite{JacobsKhare2026cABSstab}, which reduces to the vector model as $q\to\infty$, we repeated the second scan at $q=20$, $5$, $2$, $1.5$ and $1.1$, for $\kappa=0.05$, $0.1$ and $0.2$ and $0.0025\le\omega\le0.06$, with the same confirmation at $L=320$ and at half the spacing; at $q=10^6$ the code reproduces the quartets of Table~\ref{tab:window} at $\kappa=0.1$, $\omega=0.0075$, $0.015$ and $0.035$. The in-gap quartet persists, in narrow bands of frequency, down to $q=2$, and grows as $q$ decreases: its largest growth rate at $\kappa=0.1$ is $0.0083$ at $q=20$, $0.013$ at $q=5$ and $0.0205$ at $q=2$, against $0.0073$ for the vector model, and it reaches $0.023$ at $q=5$, $\kappa=0.2$. At $q=1.5$ one remains ($\kappa=0.05$, $\omega=0.0175$: $0.0105+0.889i$), and at $q=1.1$ none. For $q\le2$ a stronger oscillatory instability appears outside the gap, embedded in the continuum and confirmed in the same way, up to $0.060+2.23i$ at $q=1.1$, $\kappa=0.1$; it is absent at $q=5$ and $20$ for these $\kappa$. A further scan at $\kappa=0.3$, $0.5$, $0.75$, $1$ and $1.2$, for $\omega\le0.1$ and with the same confirmation, finds at $\kappa=0.3$ the in-gap quartet still present at $q=20$, where it crosses into the continuum as $\omega$ increases, and an embedded one at $q=5$; at $\kappa\ge0.5$ there is none at any $q$. At every $q$ scanned, waves at small $\kappa$ and small $\omega$ are therefore unstable, though not at every point: at $q=1.1$, $\kappa=0.2$ nothing is confirmed.

\subsection{No other oscillatory instability}
\label{sec:noosc}

Outside the window every complex eigenvalue found for $\omega>0$ is a finite-volume collision, with real parts from $10^{-3}$ to $0.04$ that fall with the box. Followed at $L=80$ and $160$ with the matrix-free solver ($a=0.05$), the leading real part at $\omega=0.1$ halves exactly when the box doubles ($0.0099$ to $0.0049$ at $\kappa=2$, $0.0136$ to $0.0068$ at $\kappa=2.5$, $0.0166$ to $0.0083$ at $\kappa=3$); at $\kappa=5$, $\omega=0.047$ it falls from $0.0231$ to $0.0128$; and at $\kappa=0.5$, $\omega=0.3$ and $\kappa=1.5$, $\omega=0.5$ no eigenvalue off the imaginary axis remains at $L=160$. The vector waves with $\omega>0$ are therefore spectrally stable for $0.05\le\kappa\le2$ outside the window, and below $\omega_c(\kappa)$ for $2<\kappa\le5$, on boxes up to $L=160$; growth rates below about $10^{-3}$ are beyond our resolution.

\subsection{Binding and stability}
\label{sec:binding}

\begin{figure}[t]
\includegraphics[width=\columnwidth]{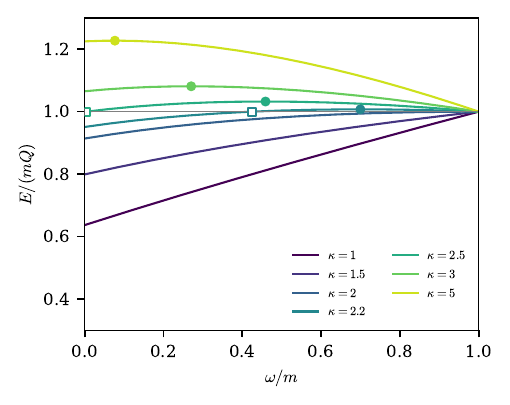}
\caption{Energy per unit charge, $E/(mQ)$, for $\omega>0$, from Eq.~\eqref{eq:EQhyp}, at $\kappa=1$, $1.5$, $2$, $2.2$, $2.5$, $3$, $5$. Dots: $\omega_c$, where $E/Q$ has its maximum, Eq.~\eqref{eq:EQprime}; the waves to the right of the dot are unstable. Squares: $\omega_b$, where $E=mQ$ (at $\kappa=2.2$ and $2.5$; for $\kappa\ge2.504$, $E>mQ$ at every $\omega>0$). Gray: $E=mQ$.}
\label{fig:EQ}
\end{figure}

Since $dE/d\omega=\omega\,dQ/d\omega$,
\begin{equation}
\frac{d}{d\omega}\frac{E}{Q}=\frac{Q'}{Q}\left(\omega-\frac{E}{Q}\right),
\label{eq:EQprime}
\end{equation}
and $E-\omega Q=\kappa\int dx\,\mathcal L_I>0$, so $E/Q>\omega$ and $E/Q$ is stationary only where $Q'=0$. Since $H_2/Q=K/I=2F_-/F_+-1$, Eqs.~\eqref{eq:E} and \eqref{eq:hyp} give $E/Q$ itself in closed form, without the beta function or the prefactor $\mathcal C$:
\begin{equation}
\frac{E}{mQ}=\kappa\left(\frac{2F_-}{F_+}-1\right)+(1-\kappa)\,\frac{\omega}{m}.
\label{eq:EQhyp}
\end{equation}
By Eqs.~\eqref{eq:EQprime} and \eqref{eq:sign}, $E/Q$ increases with $\omega$ wherever $dQ/d\omega<0$, decreases wherever $dQ/d\omega>0$, and tends to $m$ as $\omega\to m$. For $0<\kappa\le2$ it increases on the whole branch, for every $0<\omega<m$, and stays below $m$: every wave is bound, $E<mQ$ (Eq.~\eqref{eq:EQhyp} gives a largest value of $E/Q$ below $m$ for every $\kappa$ from $0.01$ to $2$). For $\kappa>2$ it increases on $(0,\omega_c)$, has its maximum exactly at $\omega_c$, where it exceeds $m$, and decreases to $m$ on $(\omega_c,m)$ (Fig.~\ref{fig:EQ}). The binding frequency $\omega_b(\kappa)$ is the root of $E=mQ$ in Eq.~\eqref{eq:EQhyp} below $\omega_c$; the waves with $\omega<\omega_b$ are bound.

\paragraph*{How $\omega_b$ falls from $m$ to $0$.} As $\kappa\to2^+$, $\omega_b$ starts at the edge of the gap. Its slope there follows from the expansion of the charge used for Eq.~\eqref{eq:wck2}, $d\ln Q/d\epsilon=p/\epsilon+b$ with $p=(2-\kappa)/2\kappa$ and $\epsilon=1-\omega/m$. With $f=E/(mQ)-1$, Eq.~\eqref{eq:EQprime} becomes $df/d\epsilon=-(d\ln Q/d\epsilon)(\epsilon+f)$, whose solution with $f=0$ at the edge is, to second order,
\begin{equation}
f=-\frac{\epsilon}{1+p}\left(p+\frac{b\,\epsilon}{2+p}\right).
\end{equation}
For $\kappa>2$, $p<0$ and $f$ is a parabola in $\epsilon$ that is positive near the edge and vanishes at $\epsilon=-p(2+p)/b$, which is $\omega_b$. Its maximum lies halfway, at $\epsilon=-p(2+p)/2b$, which to leading order in $\kappa-2$ is the zero of $d\ln Q/d\epsilon$, $\epsilon=-p/b$, that is $\omega_c$, as Eq.~\eqref{eq:EQprime} requires. With $p=-(\kappa-2)/4+O((\kappa-2)^2)$ and $b(2)=\frac18$,
\begin{equation}
\begin{aligned}
m-\omega_b&=4(\kappa-2)\,m+O\big((\kappa-2)^2\big)\\
&=2\,(m-\omega_c)\big[1+O(\kappa-2)\big]:
\end{aligned}
\label{eq:wbk2}
\end{equation}
the unbound stable interval $(\omega_b,\omega_c)$ opens as fast as the unstable one, $(\omega_c,m)$. The closed form confirms it: $(m-\omega_b)/[4(\kappa-2)m]=0.9998$, $0.998$, $0.982$ at $\kappa=2.0001$, $2.001$, $2.01$, and $(m-\omega_b)/(m-\omega_c)=2.0000$, $1.9995$, $1.9951$. Away from $\kappa=2$, $\omega_b$ falls faster than $\omega_c$: $\omega_b=0.817$, $0.664$, $0.424$, $0.246$, $0.110$, $0.004$ at $\kappa=2.05$, $2.1$, $2.2$, $2.3$, $2.4$, $2.5$, against $\omega_c=0.908$, $0.828$, $0.700$, $0.600$, $0.522$, $0.459$. It reaches $\omega=0$ at $\kappa=2.504$, where $E/Q=m$ at $\omega=0$; the value of $E/(mQ)$ at $\omega=0$ rises with $\kappa$ ($0.914$ at $\kappa=2$, $0.951$ at $2.2$, $1$ at $2.504$, $1.065$ at $3$, $1.225$ at $5$). For $\kappa\ge2.504$ every wave with $\omega\ge0$ is unbound. The waves also exist for $\omega<0$, and for $\kappa>2.504$ the root of $E=mQ$ continues onto that branch, where it separates the bound waves from the unbound ones; it is taken up with the negative branch in Sec.~\ref{sec:negbinding}.

\begin{figure*}[t]
\includegraphics[width=\textwidth]{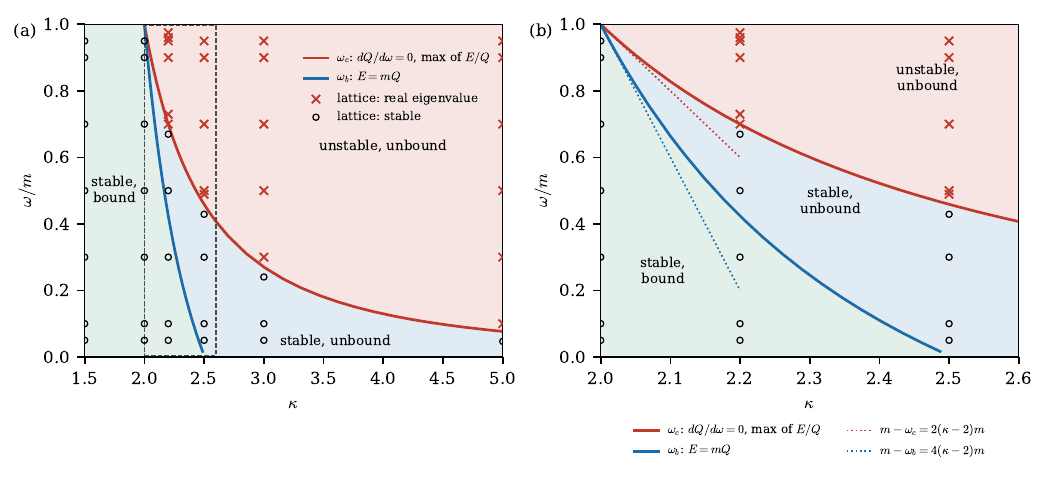}
\caption{Binding and stability for $\omega>0$, from the closed forms, with the lattice verdicts of the scan. Red curve: $\omega_c(\kappa)$, where $dQ/d\omega=0$ and $E/Q$ has its maximum; a real eigenvalue is present above it. Blue curve: $\omega_b(\kappa)$, where $E=mQ$; the waves below it are bound. The three regions are stable and bound (green), stable and unbound (blue), unstable and unbound (red). (a) $1.5\le\kappa\le5$; $\omega_b$ reaches $\omega=0$ at $\kappa=2.504$. For $\kappa\le2$ every wave is bound, and stable except in the small-$\kappa$ window of Sec.~\ref{sec:window}, outside the range shown. (b) The dashed box of (a), $2\le\kappa\le2.6$, with the slopes at $\kappa=2$, Eqs.~\eqref{eq:wck2} and \eqref{eq:wbk2} (dotted).}
\label{fig:wb}
\end{figure*}

The two curves $\omega_c(\kappa)$ and $\omega_b(\kappa)$ divide the positive branch into three regions, as in the scalar model \cite{CJK2026SS} (Fig.~\ref{fig:wb}): stable and bound below $\omega_b$, stable and unbound between $\omega_b$ and $\omega_c$, and unstable and unbound above $\omega_c$. The middle region opens at $\kappa=2$ with width $2(\kappa-2)m$, Eqs.~\eqref{eq:wck2} and \eqref{eq:wbk2}, widens as $\omega_b$ falls, and for $\kappa\ge2.504$ is the whole interval $(0,\omega_c)$ (Fig.~\ref{fig:wb}b). Every lattice verdict of the scan falls in the region the closed forms assign it. At $\kappa=2.2$ the scan has stable waves in both stable regions, bound at $\omega=0.05$, $0.1$ and $0.3$ and unbound at $0.5$ and $0.67$, and a real eigenvalue from $\omega=0.70$ up; at $\kappa=2.5$ the stable waves, $\omega=0.05$ to $0.43$, are all unbound.

Binding and stability are related on the positive branch only in part, and three statements make this precise. \emph{No bound wave carries the real instability}: $E/Q>m$ on the whole unstable interval $(\omega_c,m)$, so $E<mQ$ forces $\omega<\omega_b<\omega_c$, where $dQ/d\omega<0$. \emph{Stable waves need not be bound}: the waves between $\omega_b$ and $\omega_c$ are stable and unbound. \emph{Bound waves need not be stable}: the waves of the small-$\kappa$ window of Sec.~\ref{sec:window} are bound, since every wave with $\kappa\le2$ is, and carry the weak quartet, as do the bound waves of the scalar model at small $\kappa$ and small $\omega$ \cite{CJK2026SS}. Binding excludes the real instability, but it is neither sufficient nor necessary for stability, on this branch as on the negative one (Sec.~\ref{sec:negbinding}).

\subsection{Charge above the critical value at $\kappa=2$}
\label{sec:collapse}

At $\kappa=2$ every vector wave carries more than the NLS critical charge, Eq.~\eqref{eq:Qk2}, but the positive branch covers only $Q_c<Q<1.180\,Q_c$, so that no wave on this branch carries a larger charge. We evolve the same NLS-collapsing data as in Ref.~\cite{CJK2026SS}, $\phi=(1+\delta)\phi_0$ with $\phi_0$ the NLS ground state at frequency $0.05$ and $Q/Q_c=1.10$, $1.44$, $2.25$, as the spinor $u=\phi$, $v=-\phi'/2m$, with $a=0.05$, $L=600$ and $T=300$. Charge is measured in $|x|<15$.

\begin{table}[t]
\caption{NLS-collapsing data at $\kappa=2$ ($\mu=0.05$) in the vector model. NLS: time at which the peak density reaches ten times its initial value. VV: charge retained in $|x|<15$ at $t=300$, rotation frequency $\omega_{\rm eff}$ of the core over the last quarter of the run, and the frequency $\omega^*$ of the solitary wave with the retained charge (none exists below $Q_c$); peak density over the last quarter (mean) against that of the solitary wave.}
\label{tab:collapse}
\begin{ruledtabular}
\begin{tabular}{cccccc}
$Q/Q_c$ & NLS & retained & $\omega_{\rm eff}$ & $\omega^*$ & peak / wave \\
\hline
1.10 / 1.12 & $t=19.6$ & 95.4\% & 0.593 & 0.549 & 1.100 / 1.164 \\
1.44 / 1.46 & $t=5.71$ & 18.8\% & 1.000 & none & -- \\
2.25 / 2.28 & $t=1.90$ & 7.2\% & -- & none & -- \\
\end{tabular}
\end{ruledtabular}
\end{table}

\begin{figure*}[t]
\includegraphics[width=\textwidth]{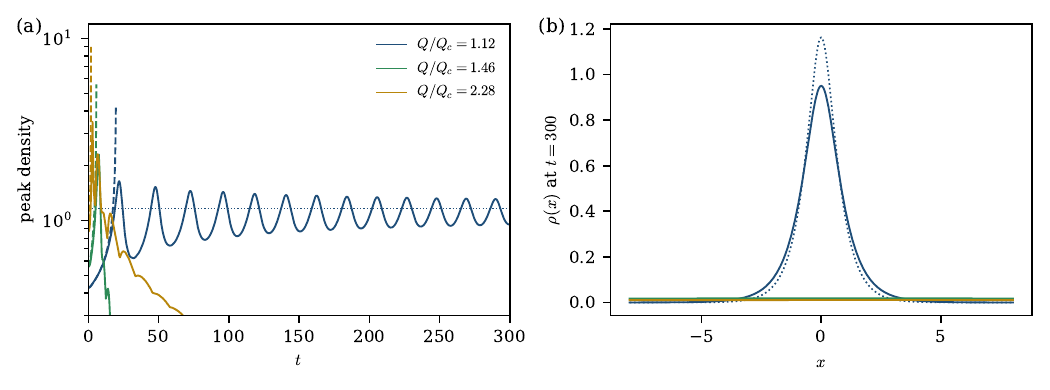}
\caption{NLS-collapsing data at $\kappa=2$ in the vector model. (a) Peak density against time, in VV (solid) and in NLS (dashed, up to ten times the initial peak), with the peak density of the solitary wave of the retained charge (dotted). (b) Density at $t=300$ (solid) and the solitary wave of the retained charge (dotted); only the first case has one.}
\label{fig:collapse}
\end{figure*}

Table~\ref{tab:collapse} and Fig.~\ref{fig:collapse} give the result (the first $Q/Q_c$ is the NLS value, the second the Dirac one). In NLS the three data collapse, by $t=19.6$, $5.7$ and $1.9$. In the vector model none does, but only the first settles. At $Q=1.116\,Q_c$, inside the range of the positive branch, the core keeps $95\%$ of the charge and becomes a solitary wave that is still breathing at $t=300$: its peak density oscillates between $0.93$ and $1.33$ about the solitary-wave value $1.164$, and its rotation frequency, $0.593$, lies $8\%$ above that of the solitary wave of the retained charge, $\omega^*=0.549$. At $Q=1.458\,Q_c$ and $2.278\,Q_c$, above the top of the positive branch, the peak density first rises, to $2.30$ and $3.49$, and the core then disperses: at $t=300$ it retains $19\%$ of the charge, still falling and rotating at $\omega_{\rm eff}=m$, and $7\%$. Since $Q$ is then below $Q_c$, no solitary wave of that charge exists, and the data neither collapse nor settle. Charge and energy are conserved to $3\times10^{-8}$ in the first two runs; in the third, the narrowest, to $10^{-5}$ and $10^{-4}$, so its resolution at the peak is marginal, although its outcome is the same as that of the second. Charge above $Q_c$ is thus not a route to collapse in the vector model at $\kappa=2$ either; where no stable wave carries it, it is radiated away.

\subsection{The massive Thirring point, $\omega>0$}
\label{sec:mtpos}

The integrable point $\kappa=1$ lies between the two departures from stability found above: the weak window at small $\kappa$ (Sec.~\ref{sec:window}) and the real instability above $\kappa=2$. At $\kappa=1$ the spectrum is free of eigenvalues off the imaginary axis at every scanned frequency, $\omega=0.05$, $0.1$, $0.3$, $0.5$, $0.7$, $0.9$ and $0.95$, without even a finite-volume collision above $10^{-3}$, as the orbital stability of the massive Thirring solitons requires \cite{PelinovskyShimabukuro2014,Contreras2016}. There $Q=2\arccos(\omega/m)$ and $E=2\beta$, so $dQ/d\omega=-2/\beta<0$ and $E/Q=\beta/\arccos(\omega/m)<m$: the waves are stable and bound at every $\omega$.

\section{Negative frequencies}
\label{sec:neg}

\begin{figure}[t]
\includegraphics[width=\columnwidth]{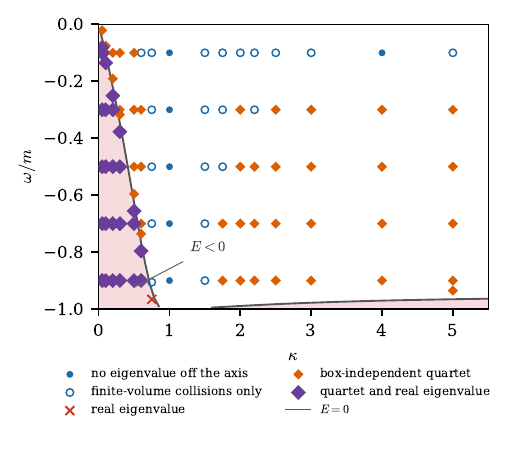}
\caption{$\omega<0$: spectral verdicts, SLAC on odd grids, boxes $L$ and $2L$. Gray: $\omega=\omega_E(\kappa)$, where $E=0$, from the closed form, with $E<0$ shaded; for $\kappa\le0.85$ it crosses the branch, and for $\kappa>0.85$ it lies close to $-m$ (Fig.~\ref{fig:omegaE}). Below it, $E<0$. Open circles: complex eigenvalues whose real part falls with $L$ or which change identity between the two boxes.}
\label{fig:mapneg}
\end{figure}

On the negative branch $dQ/d\omega<0$ for every $\kappa$ and every $-m<\omega<0$ (we have evaluated it from $\kappa=0.02$ to $100$, from $\omega=-10^{-4}$ to within $10^{-8}$ of $-m$), so the V--K mechanism plays no role. Figure~\ref{fig:mapneg} shows the verdicts. Of the 94 points, 42 carry a box-independent quartet, 25 a quartet and a real eigenvalue, one a real eigenvalue alone, six no eigenvalue off the axis (all five at $\kappa=1$, and $\kappa=4$, $\omega=-0.1$), and 20 only finite-volume collisions.

\subsection{A real instability where the energy vanishes}
\label{sec:e0}

\begin{figure}[t]
\includegraphics[width=\columnwidth]{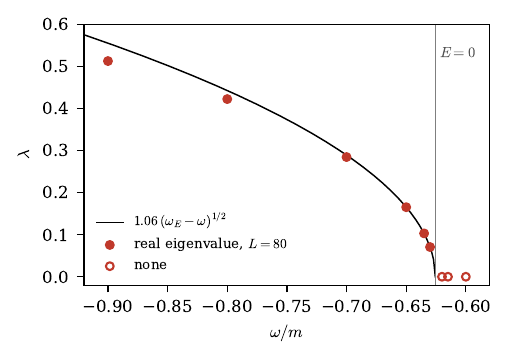}
\caption{$\kappa=0.5$: the real eigenvalue against $\omega$ near the zero of the energy, $\omega_E=-0.6256$ (vertical line), $L=80$. Open circles: no real eigenvalue.}
\label{fig:e0}
\end{figure}

For $\kappa\le0.75$ a real eigenvalue is present at every scanned point with $E<0$, 26 points in all, and at none with $E>0$. The lattice brackets the closed-form zero of the energy at every $\kappa$ (Table~\ref{tab:wE}), in agreement with the energy-vanishing condition of Ref.~\cite{Berkolaiko2015}. That reference found the same picture at $\kappa=\frac12$, $2$ and $3$: at the zero of $E$ two imaginary eigenvalues meet at the origin and become a real pair below it, at $\omega_E\approx-0.6276$ for $\kappa=\frac12$ (the closed form gives $-0.6256$). The bifurcation at $E=0$ is proved there; that the real pair persists on the whole interval $(-m,\omega_E)$ is shown numerically. The scan extends this to $\kappa=0.05$ to $0.75$ and, near $\omega=-m$, to $\kappa=2$, $3$, $4$ and $5$. At $\kappa=0.5$, followed on a finer grid of frequencies, the eigenvalue switches on between $\omega=-0.620$ and $-0.630$, bracketing $\omega_E=-0.6256$, and grows as $\lambda=c\,(|\omega|-|\omega_E|)^{1/2}$ with $c=1.065$, $1.063$, $1.059$, $1.043$, $1.011$ at $\omega=-0.63$, $-0.635$, $-0.65$, $-0.70$, $-0.80$, identical at $L=40$ and $80$ (Fig.~\ref{fig:e0}). At small $\kappa$ and large $|\omega|$ the waves with $E<0$ carry more than one real eigenvalue ($1.759$ and $1.413$ at $\kappa=0.05$, $\omega=-0.9$).

\begin{table}[t]
\caption{Real instability for $\omega<0$. $\omega_E$: the zero of the energy, from the closed form (Sec.~\ref{sec:modelneg}); a real eigenvalue is present for $-m<\omega<\omega_E$, where $E<0$. Lattice: frequencies bracketing the onset (none / real $\lambda$, box $2L$). $^b$Dense, both centerings, the two finest spacings ($a=0.033$ and $0.025$ at $\kappa=2$ and $3$, $0.02$ and $0.0167$ at $\kappa=4$ and $5$), $L=80$, with a box check (Sec.~\ref{sec:accuracy}); $^c$matrix-free, $a=0.05$; at $\kappa=5$ no point with $E>0$ was computed densely.}
\label{tab:wE}
\begin{ruledtabular}
\begin{tabular}{lcc}
$\kappa$ & $\omega_E$ (closed form) & lattice bracket \\
\hline
0.05 & $-0.0513$ & $-0.0213$ / $-0.0813$: 0.3333 \\
0.1 & $-0.1051$ & $-0.0751$ / $-0.1351$: 0.3194 \\
0.2 & $-0.2208$ & $-0.1908$ / $-0.2508$: 0.2905 \\
0.3 & $-0.3472$ & $-0.3172$ / $-0.3772$: 0.2589 \\
0.5 & $-0.6256$ & $-0.5956$ / $-0.6556$: 0.1831 \\
0.6 & $-0.7660$ & $-0.7360$ / $-0.7960$: 0.1367 \\
0.75 & $-0.9359$ & $-0.9059$ / $-0.9659$: 0.0572 \\
2 & $-0.9891$ & $-0.9851^c$ / $-0.9931$: 0.00555$^b$ \\
3 & $-0.9777$ & $-0.9737$ / $-0.9857$: 0.0112$^b$ \\
4 & $-0.9704$ & $-0.9650$ / $-0.9750$: 0.0115$^b$ \\
5 & $-0.9655$ & -- / $-0.9735$: 0.0160$^b$ \\
\end{tabular}
\end{ruledtabular}
\end{table}

On the zero of $E$ close to $-m$ for $\kappa\ge2$ the waves are wide, and the eigenvalues near zero include the pair split off the translation mode by the lattice; we resolve them with the dense protocol of Sec.~\ref{sec:accuracy}, both centerings and spacings down to $a=0.025$ (to $0.0167$ at $\kappa=4$ and $5$). Once the split pair is small, a single real pair remains, the same for both centerings, at every fine spacing and on the larger box (Table~\ref{tab:wE}). At $\kappa=2$, $\omega=-0.9931$ ($E/Q=-0.054$) it is $\lambda=0.00555$. At $\kappa=3$ it is $0.0112$ at $\omega=-0.9857$ and $0.0116$ at $-0.99$, and there is none at $-0.9737$, where $E>0$. At $\kappa=4$ ($\omega_E=-0.9704$) it is $0.0115$, $0.0149$ and $0.0149$ at $\omega=-0.975$, $-0.98$ and $-0.99$, and there is none at $-0.965$ ($E>0$). At $\kappa=5$ ($\omega_E=-0.9655$) it is $0.0160$, $0.0187$ and $0.0169$ at $\omega=-0.9735$, $-0.98$ and $-0.99$, the same to three digits at $a=0.025$, $0.02$ and $0.0167$ and at $L=120$. The real pair is therefore present at every scanned point with $E<0$ and absent at every one with $E>0$, at $\kappa=2$ to $5$ as at $\kappa\le0.75$. Close to $\omega_E$ the coefficient $\lambda/(|\omega|-|\omega_E|)^{1/2}$ is $0.087$ at $\kappa=2$, $0.125$ at $\kappa=3$, $0.170$ at $\kappa=4$ and $0.179$ at $\kappa=5$, an order of magnitude below the value at $\kappa=0.5$. Farther from $\omega_E$ the growth rate no longer follows the square root: at $\kappa=4$ it is the same at $\omega=-0.98$ and $-0.99$, and at $\kappa=5$ it is smaller at $-0.99$ than at $-0.98$. The waves with $E<0$ near $-m$ for $\kappa\ge2$ are in any case unstable through the quartet of Sec.~\ref{sec:quartet}.

\subsection{An oscillatory instability}
\label{sec:quartet}
\label{sec:osc}

\begin{figure*}[t]
\includegraphics[width=\textwidth]{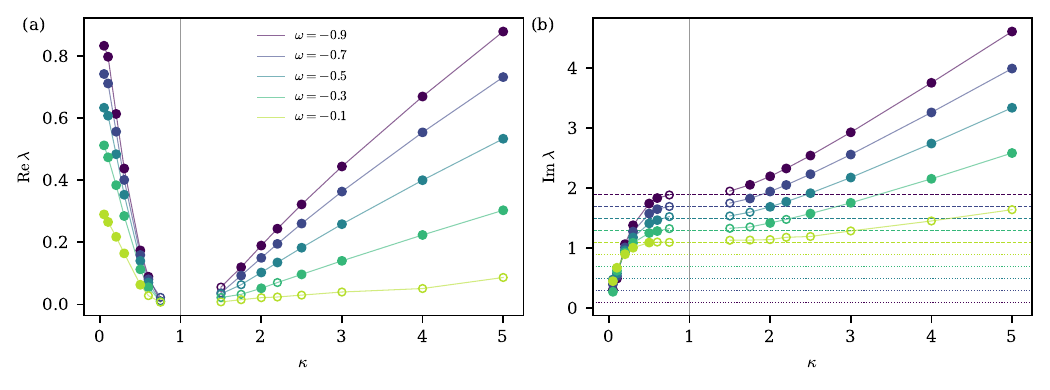}
\caption{$\omega<0$: (a) real and (b) imaginary part of the leading complex eigenvalue of Table~\ref{tab:vvq}. Filled: the same eigenvalue at $L$ and $2L$; open: not settled. At $\kappa=1$ there is none. Dashed and dotted: the continuum thresholds $m+|\omega|$ and $m-|\omega|$.}
\label{fig:vvq}
\end{figure*}

Of the 94 points on the negative branch, 67 carry a complex quartet whose eigenvalue is the same at $L$ and $2L$ to three or four digits (Table~\ref{tab:vvq}, Fig.~\ref{fig:vvq}). It appears at every scanned frequency for $0.05\le\kappa\le0.5$, at every frequency but $\omega=-0.1$ at $\kappa=0.6$, for every $\kappa$ from $1.75$ to $5$ at $\omega\le-0.7$, at $\omega=-0.5$ from $\kappa=2$, and at $\omega=-0.3$ at $\kappa=2$ and for $\kappa\ge2.5$. At all of these points $dQ/d\omega<0$, and at 42 of them $E>0$; neither condition predicts it. At $\omega=-0.1$ for $\kappa\ge1.75$ the leading complex eigenvalue falls with the box and is not settled, except at $\kappa=4$, where there is none. The growth rate increases with $|\omega|$ at fixed $\kappa$, and with $|\kappa-1|$ on either side of the massive Thirring point, from $0.05$ at $\kappa=2$, $\omega=-0.3$ to $0.88$ at $\kappa=5$, $\omega=-0.9$, and to $0.83$ at $\kappa=0.05$, $\omega=-0.9$. For $\kappa\ge1.5$ the frequency lies above $m+|\omega|$, in the overlap of the two continuum branches, where the quartet of the complementary generalized ABS model was found \cite{JacobsKhare2026cABSstab}. For $\kappa<1$ it lies below $m+|\omega|$, and for $\kappa\le0.2$ well below, between $0.27$ and $1.07$; at small $\kappa$ the waves carry several quartets of comparable size (three, with real parts $0.29$, $0.29$ and $0.28$, at $\kappa=0.05$, $\omega=-0.1$).

\paragraph*{Toward $\omega=0$.} Followed toward $\omega=0$ at $\kappa=0.2$ and $0.3$ ($L=40$ and $80$), the quartet, box-independent at every step, weakens steadily ($0.218$ at $\omega=-0.1$ to $0.058$ at $\omega=-0.02$ for $\kappa=0.2$; $0.164$ to $0.058$ for $\kappa=0.3$). A second scan follows it at $\kappa=0.05$ and $0.1$ to $\omega=-0.0025$, with the protocol of Sec.~\ref{sec:window}. At each frequency it finds two quartets, confirmed at $L=320$ and at half the spacing, and the larger growth rate falls toward zero, from $0.118$ and $0.100$ at $\omega=-0.02$ to $0.032$ and $0.021$ at $\omega=-0.0025$, roughly as $|\omega|^p$ with $p$ between $0.6$ and $0.75$; at $\omega=0$ there is none. At $\kappa=0.1$ the frequencies of these quartets near $\omega=0$, $0.858$ and $0.95$, are those of two of the bands of the positive-branch window, $0.853$ and $0.946$ (Sec.~\ref{sec:window}). The instability thus returns to the imaginary axis at $\omega=0$, or comes within $10^{-3}$ of it. On the negative branch it is the rule, at every $\kappa$ we scanned except near the integrable point; on the positive branch it survives only in narrow bands at small $\kappa$ and small $\omega$.

\begin{table*}[t]
\caption{$\omega<0$: leading complex eigenvalue in the physical sector at box $2L$ ($L=80$, or $160$ at $\kappa\le0.1$), at the finest spacing computed. Unmarked entries: the same eigenvalue at $L$ within $|\Delta\lambda|<0.03$ and 15\% in the real part. $^*$: the real part falls from $L$ to $2L$, or the mode changes, not settled. $^{\rm r}$: a real eigenvalue is also present ($E<0$). $^\dagger$: $\omega=-0.9059$. None: no eigenvalue off the imaginary axis.}
\label{tab:vvq}
\begin{ruledtabular}
\begin{tabular}{cccccc}
$\kappa$ & $\omega=-0.9$ & $-0.7$ & $-0.5$ & $-0.3$ & $-0.1$ \\
\hline
0.05 & $0.832+0.31i$\textsuperscript{r} & $0.741+0.40i$\textsuperscript{r} & $0.633+0.48i$\textsuperscript{r} & $0.512+0.27i$\textsuperscript{r} & $0.290+0.45i$\textsuperscript{r} \\
0.1 & $0.797+0.49i$\textsuperscript{r} & $0.711+0.53i$\textsuperscript{r} & $0.607+0.58i$\textsuperscript{r} & $0.473+0.62i$\textsuperscript{r} & $0.265+0.67i$ \\
0.2 & $0.613+1.07i$\textsuperscript{r} & $0.556+1.01i$\textsuperscript{r} & $0.483+0.97i$\textsuperscript{r} & $0.384+0.93i$\textsuperscript{r} & $0.218+0.90i$ \\
0.3 & $0.437+1.38i$\textsuperscript{r} & $0.401+1.28i$\textsuperscript{r} & $0.353+1.18i$\textsuperscript{r} & $0.285+1.09i$ & $0.164+1.01i$ \\
0.5 & $0.174+1.74i$\textsuperscript{r} & $0.159+1.58i$\textsuperscript{r} & $0.140+1.41i$ & $0.113+1.25i$ & $0.063+1.09i$ \\
0.6 & $0.090+1.84i$\textsuperscript{r} & $0.081+1.65i$ & $0.071+1.47i$ & $0.055+1.29i$ & $0.028+1.10i$$^{*}$ \\
0.75 & $0.011+1.89i$$^{*\dagger}$ & $0.023+1.70i$$^{*}$ & $0.010+1.53i$$^{*}$ & $0.009+1.33i$$^{*}$ & $0.007+1.10i$$^{*}$ \\
1 & none & none & none & none & none \\
1.5 & $0.056+1.95i$$^{*}$ & $0.038+1.75i$$^{*}$ & $0.034+1.54i$$^{*}$ & $0.022+1.33i$$^{*}$ & $0.008+1.13i$$^{*}$ \\
1.75 & $0.120+2.06i$ & $0.093+1.83i$ & $0.064+1.60i$$^{*}$ & $0.033+1.35i$$^{*}$ & $0.015+1.14i$$^{*}$ \\
2 & $0.190+2.20i$ & $0.150+1.95i$ & $0.103+1.69i$ & $0.052+1.42i$ & $0.022+1.14i$$^{*}$ \\
2.2 & $0.244+2.33i$ & $0.195+2.05i$ & $0.135+1.78i$ & $0.071+1.48i$$^{*}$ & $0.024+1.18i$$^{*}$ \\
2.5 & $0.322+2.54i$ & $0.260+2.23i$ & $0.183+1.92i$ & $0.097+1.58i$ & $0.030+1.20i$$^{*}$ \\
3 & $0.444+2.93i$ & $0.363+2.56i$ & $0.258+2.18i$ & $0.140+1.76i$ & $0.040+1.29i$$^{*}$ \\
4 & $0.669+3.76i$ & $0.554+3.26i$ & $0.400+2.74i$ & $0.224+2.16i$ & $0.051+1.45i$$^{*}$ \\
5 & $0.878+4.61i$ & $0.731+3.99i$ & $0.533+3.34i$ & $0.303+2.59i$ & $0.087+1.64i$$^{*}$ \\
\end{tabular}
\end{ruledtabular}
\end{table*}

\paragraph*{Convergence.} Table~\ref{tab:conv} follows eight of these quartets to $L=160$, and four to $L=320$. The eigenvalue changes by at most $4\times10^{-3}$ from $L=80$ to $L=320$, while the Krein collisions beneath it halve with each doubling (Sec.~\ref{sec:accuracy}). At $\kappa=5$, $\omega=-0.7$ the leading quartet is $0.7315+3.9942i$ at $L=80$, $160$ and $320$. Solves with the shift placed on that eigenvalue, where the shifted operator is nearly singular, also return eigenvalues of comparable size close to it ($0.719+3.995i$, $0.582+4.507i$ and $0.225+4.217i$ at $L=160$). With shifts placed beside each of these and beside the leading quartet, at ${\rm Re}\,\lambda+0.02$ and $+0.05$, none of them is found at $L=160$ or $320$; the next eigenvalues off the axis are box collisions, with real parts $0.021$ at $L=160$ and $0.011$ at $L=320$. We therefore attribute them to the ill-conditioned solve: the waves there carry one unstable quartet.

\begin{table*}[t]
\caption{$\omega<0$: the leading complex eigenvalue against the box size ($L=80$: odd-grid scan, $a=0.1$ or $0.05$; $L=160$ and $320$: matrix-free, $a=0.05$; all on grids with an odd number of sites).}
\label{tab:conv}
\begin{ruledtabular}
\begin{tabular}{cccc}
$\kappa$, $\omega$ & $L=80$ & $L=160$ & $L=320$ \\
\hline
$0.5$, $-0.3$ & $0.1130+1.2527i$ & $0.1130+1.2527i$ & -- \\
$0.5$, $-0.1$ & $0.0634+1.0941i$ & $0.0634+1.0941i$ & $0.0634+1.0941i$ \\
$2$, $-0.5$ & $0.1029+1.6897i$ & $0.1029+1.6898i$ & -- \\
$2$, $-0.3$ & $0.0521+1.4207i$ & $0.0528+1.4241i$ & $0.0528+1.4242i$ \\
$2.5$, $-0.3$ & $0.0968+1.5769i$ & $0.0969+1.5767i$ & -- \\
$3$, $-0.5$ & $0.2584+2.1777i$ & $0.2584+2.1777i$ & $0.2584+2.1777i$ \\
$3$, $-0.3$ & $0.1403+1.7561i$ & $0.1403+1.7561i$ & -- \\
$5$, $-0.7$ & $0.7315+3.9942i$ & $0.7315+3.9942i$ & $0.7315+3.9942i$ \\
\end{tabular}
\end{ruledtabular}
\end{table*}

\subsection{Binding on the negative branch}
\label{sec:negbinding}

\begin{figure*}[t]
\includegraphics[width=\textwidth]{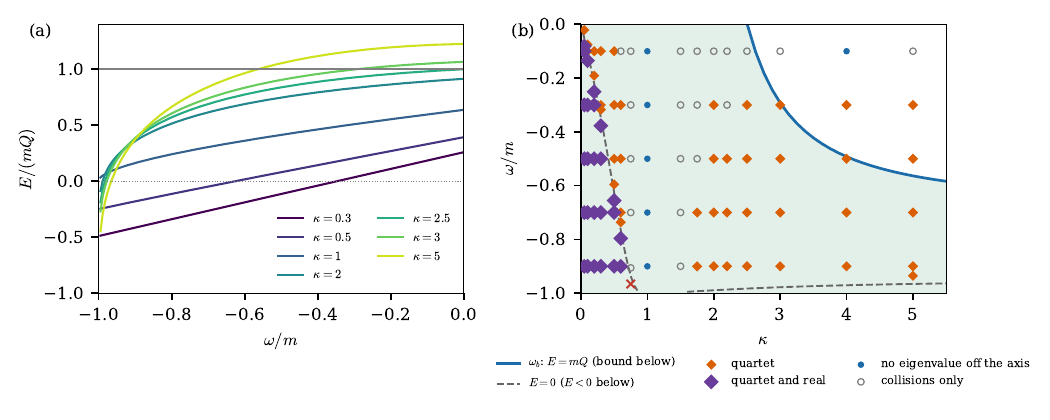}
\caption{Binding on the negative branch. (a) $E/(mQ)$ from Eq.~\eqref{eq:EQneg} at $\kappa=0.3$, $0.5$, $1$, $2$, $2.5$, $3$, $5$; gray: $E=mQ$; dotted: $E=0$. (b) Shaded: bound waves, $E<mQ$; blue curve: $\omega_b(\kappa)$ for $\kappa>2.504$; dashed: $E=0$, below which $E<0$. Symbols: lattice verdicts of the scan at $L$ and $2L$.}
\label{fig:negbinding}
\end{figure*}

On the negative branch Eq.~\eqref{eq:hypneg} gives
\begin{equation}
\frac{E}{mQ}=\kappa\left(\frac{2\bar F_-}{\bar F_+}-1\right)-(1-\kappa)\,\frac{|\omega|}{m},\qquad z_1=\frac{1+|\omega|/m}{2},
\label{eq:EQneg}
\end{equation}
the continuation of Eq.~\eqref{eq:EQhyp}. Since $dQ/d\omega<0$, by Eq.~\eqref{eq:EQprime} $E/Q$ decreases as $|\omega|$ grows, on the whole branch (Fig.~\ref{fig:negbinding}a). For $\kappa\le2$ every wave on this branch is bound. For $2<\kappa<2.504$ so is every wave on this branch, since there the binding frequency is positive. For $\kappa\ge2.504$ it is negative, $\omega_b=-|\omega_b|$, and the waves with $|\omega|>|\omega_b|$ are bound and those with $|\omega|<|\omega_b|$ unbound. Where $E<0$, $E/Q$ is negative.

\paragraph*{Large $\kappa$.} The limit of $E/Q$ as $\kappa\to\infty$ is the same function on both branches, and we derive it from the positive-branch form, Eq.~\eqref{eq:EQhyp}, whose continuation is Eq.~\eqref{eq:EQneg}. As $\kappa\to\infty$, $c\to\frac12$, where $F_\pm=(1-z)^{\mp1/2}$ and $2F_-/F_+-1=\omega/m$. Since Eq.~\eqref{eq:EQhyp} reads $E/(mQ)=\omega/m+\kappa\,(2F_-/F_+-1-\omega/m)$ and $c-\frac12=1/\kappa$, the limit of $E/Q$ is $\omega$ plus the derivative of $2F_-/F_+$ with respect to $c$ at $c=\frac12$. That derivative reduces to elementary integrals (with $\psi(n+\frac12)-\psi(\frac12)=\int_0^1dt\,t^{-1/2}(1-t^n)/(1-t)$, the series sum term by term), and the result, which agrees with Eq.~\eqref{eq:hyp} to 40 digits at every frequency we tested, is
\begin{equation}
\frac{E}{mQ}\to\frac{\omega}{m}+\frac{\beta}{m}\arccos\frac{\omega}{m}\qquad(\kappa\to\infty).
\label{eq:EQinf}
\end{equation}
The same steps applied to Eq.~\eqref{eq:EQneg}, with $\bar F_\pm$ and $z_1$, give the same limit on the negative branch, where for $\omega=-|\omega|$ it reads $E/(mQ)\to-|\omega|/m+(\beta/m)\arccos(-|\omega|/m)$. Its maximum, $\pi/2$, lies at $\omega=0$, the limit of $\omega_c$, so that at large $\kappa$ every wave with $\omega\ge0$ is unbound. It equals $1$ on the negative branch, at
\begin{equation}
\omega_b=-|\omega_b|,\qquad |\omega_b|\to0.689158\,m\qquad(\kappa\to\infty).
\label{eq:wbinf}
\end{equation}
The approach is as $1/\kappa$: the closed form gives $|\omega_b|=0.5636$, $0.6481$, $0.6863$ at $\kappa=5$, $10$, $100$, and $\kappa(0.689158-|\omega_b|/m)\to0.2719$ from its values at $\kappa=10^3$ to $10^5$. For the scalar model the corresponding limits are $\omega_c\to m/\sqrt2$ and $\omega_b\to0.42297\,m$ \cite{CJK2026SS}, both positive; in the vector model $\omega_c\to0$ and $\omega_b\to-0.689158\,m$.

The instabilities of this branch do not follow binding (Fig.~\ref{fig:negbinding}b). The quartet is present in bound waves at every $\kappa$ of the scan from $0.05$ to $0.6$ and from $1.75$ to $5$: $E/Q=0.37$ to $0.84$ at $\omega=-0.9$ to $-0.7$ for $\kappa=2.2$ to $5$, and $0.79$, $0.84$, $0.90$ at $\omega=-0.5$ for $\kappa=2.2$, $2.5$, $3$; at $\kappa=2.5$ and $3$ it is present already at $\omega=-0.3$, where $E/Q=0.926$ and $0.997$. Unbound waves carry it too: at $\kappa=4$ and $5$ it persists above $\omega_b$, with $E/Q=1.10$ and $1.16$ at $\omega=-0.3$, and $1.05$ at $\kappa=5$, $\omega=-0.5$. On the negative branch binding is therefore neither sufficient nor necessary for stability.

\subsection{The massive Thirring point}
\label{sec:mt}

\begin{figure*}[t]
\includegraphics[width=\textwidth]{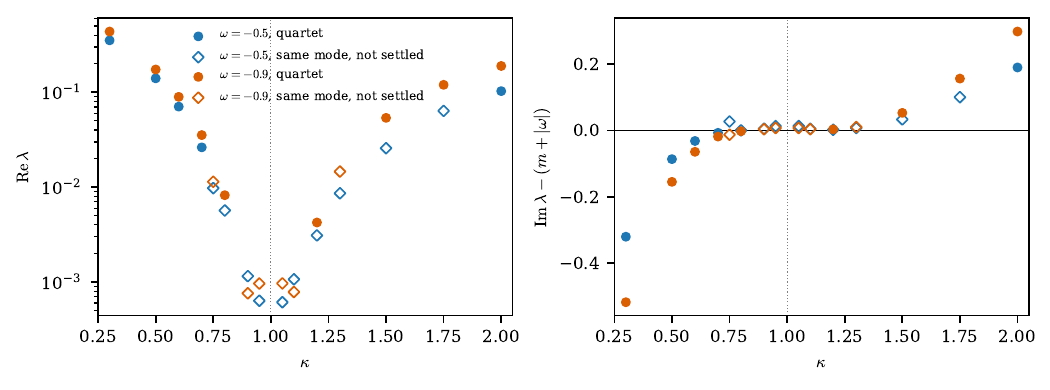}
\caption{$\omega<0$, near the massive Thirring point. Left: real part of the leading complex eigenvalue against $\kappa$, at the largest box computed ($L=80$ to $640$, odd grids). Filled: the same eigenvalue at the two largest boxes, within $|\Delta\lambda|<0.03$ and 15\% in the real part; diamonds: not settled. Right: distance of its frequency from the threshold $m+|\omega|$.}
\label{fig:kappa1}
\end{figure*}

At $\kappa=1$ the negative branch is free of eigenvalues off the imaginary axis, in agreement with the orbital stability of the massive Thirring solitons \cite{PelinovskyShimabukuro2014,Contreras2016}. It is the only case on this branch where we can establish stability. Figure~\ref{fig:kappa1} shows how the quartet behaves as $\kappa\to1$, from the scan and from matrix-free runs at $\kappa=0.7$ to $1.5$, $\omega=-0.5$ and $-0.9$, with $L$ up to $640$. Its growth rate falls steeply on both sides, roughly as $|\kappa-1|^3$ (log-log slopes between $2.4$ and $3.5$ at $\omega=-0.9$, depending on the side and the points included), and its frequency approaches $m+|\omega|$, from below for $\kappa<1$ and from above for $\kappa>1$. Close to $\kappa=1$ the eigenvalue sits so near the threshold that its eigenfunction decays slowly and large boxes are needed. At $\omega=-0.9$, $\kappa=0.8$ it is resolved at $L=320$ and $640$ ($0.0089+1.897i$ and $0.0082+1.897i$), and at $\kappa=1.2$ ($0.0043+1.899i$ and $0.0042+1.903i$), within $0.003$ of the threshold. At $\kappa=0.9$ and $1.1$ the leading mode at $\omega=-0.9$ falls with $L$ ($0.0024$ at $L=160$, $0.0006$ at $L=320$, $0.0008$ at $L=640$, the size the $|\kappa-1|^3$ trend predicts, while the frequency still moves). At $\omega=-0.5$, $\kappa=0.8$ keeps its real part ($0.0050$, $0.0047$, $0.0057$ at $L=160$, $320$, $640$) while its frequency settles onto the threshold, and $\kappa=1.2$ still drifts ($0.0046$, $0.0038$, $0.0031$). Within about $|\kappa-1|<0.1$, and at $\omega=-0.5$ near $\kappa=1$, the growth rates fall to $10^{-3}$ and below, and at $L\le640$ they cannot be separated from the box continuum. At $\kappa=0.95$ and $1.05$ the leading mode falls with the box ($0.0010$ to $0.0006$ at $\omega=-0.5$ and $0.0015$ to $0.0010$ at $\omega=-0.9$, from $L=80$ to $160$), an order of magnitude above the $10^{-4}$ the trend predicts: these are box modes, and the quartet, if present, is below what these boxes resolve. Whether the waves in that band are stable, or unstable with a growth rate too small to resolve, is therefore not settled. On present evidence the quartet exists on the whole negative branch except at $\kappa=1$, and bifurcates from the threshold $\pm i(m+|\omega|)$ at the integrable point.

\section{Nonlinear dynamics}
\label{sec:dynamics}

\begin{figure*}[t]
\includegraphics[width=\textwidth]{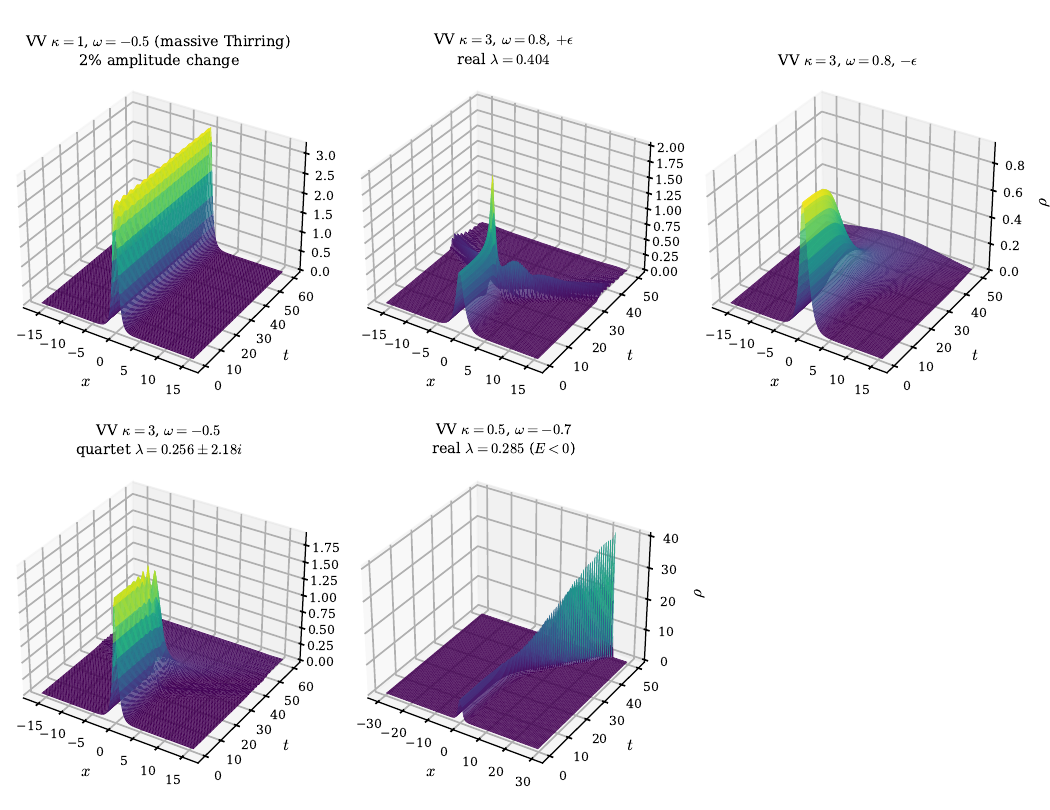}
\caption{Density $\rho(x,t)$ of solitary waves perturbed along their unstable eigenvector ($|\epsilon|=10^{-3}$), or, for the massive Thirring control, by a $2\%$ change in amplitude.}
\label{fig:evolve}
\end{figure*}

We evolve the lattice solitary wave perturbed along its own physical unstable eigenvector, $\psi(0)=\psi_0+\epsilon\,\delta$ with $\max|\epsilon\delta|=10^{-3}\max|\psi_0|$, with the SLAC derivative and fourth-order Runge--Kutta ($\Delta t=0.01$, or $0.005$ at $a=0.05$), in a box of length $120$ to $400$ so that radiation does not return during the run (Fig.~\ref{fig:evolve}). We follow one unstable wave on the positive branch and two on the negative one, with a massive Thirring wave on the negative branch as a stable control. In every unstable case the deviation first grows at the computed rate: $0.408$, $0.250$ and $0.285$ against eigenvalues $0.404$, $0.256$ and $0.285$. Charge and energy are conserved to $10^{-8}$ or better, and to $3\times10^{-5}$ in the accelerating case.

\paragraph*{Positive branch.} The wave at $\kappa=3$, $\omega=0.8$ (real eigenvalue, $E/Q=1.04$) contracts to twice its peak density and breaks into radiation with one sign of $\epsilon$, and spreads with the other. The evolution of charge above the critical value at $\kappa=2$, also on this branch, is in Sec.~\ref{sec:collapse}.

\paragraph*{Negative branch.} The massive Thirring wave at $\omega=-0.5$, perturbed by a $2\%$ change in amplitude, stays in place and breathes slightly. The quartet at $\kappa=3$, $\omega=-0.5$ grows as an oscillation of the peak until the wave disintegrates, by $t\approx30$, although $E/Q=0.90$. The wave with $E<0$ ($\kappa=0.5$, $\omega=-0.7$) does not break up. It starts to move, in either direction depending on the sign of $\epsilon$, accelerates to about $0.98$ times the speed of light by $t=45$, and narrows as it goes, from peak density $6.5$ to $40$ at $t=50$. Its energy rises meanwhile from $-0.50$ to $+0.13$ while it keeps $95\%$ of the charge, so the moving core is not a boosted copy of the original wave.

\paragraph*{Energy and momentum of a moving wave.} For a stationary wave the spatial stress vanishes at every point, $T^{11}=0$: momentum conservation, $\partial_\mu T^{\mu1}=0$, reduces to $\partial_xT^{11}=0$, and $T^{11}$ vanishes at infinity. The wave at rest also carries no momentum, so $(E,P)$ transforms as a two-vector: the wave boosted to velocity $v$ has $E'=\gamma E$ and $P'=\gamma vE$, and $E'^2-P'^2=E^2$. A wave with $E<0$ therefore moves with its momentum opposite to its velocity, and a wave with $E=0$, at $\omega=\omega_E$, has zero energy and zero momentum in every frame. The motion of the wave with $E<0$ in Fig.~\ref{fig:evolve} is not the response of a negative mass to its perturbation. It is the unstable mode growing, and the energy of the moving core, which rises through zero while the core keeps most of the charge, confirms that the core is no longer the wave it started from.

\section{Summary of results}
\label{sec:known}

This section collects the results: first against what was known (Table~\ref{tab:known}), then sorted by how they are established, and last what the paper does not address.

\begin{table*}[t]
\caption{Known results and the results of this paper (SLAC on odd grids, box sweep).}
\label{tab:known}
\begin{ruledtabular}
\begin{tabular}{p{5.2cm}p{3.8cm}p{8.2cm}}
\raggedright Statement & \raggedright Literature & \raggedright This work \tabularnewline
\hline
\raggedright $\kappa=1$ (massive Thirring): orbitally stable & \raggedright proven \cite{PelinovskyShimabukuro2014,Contreras2016} & \raggedright no eigenvalue off the axis, both branches \tabularnewline
\raggedright $0.05\le\kappa\le2$, $0<\omega<m$ & \raggedright $\omega$ close to $m$: small-amplitude waves spectrally stable: proved for the scalar model in 1D for $1<\kappa\le2$ \cite{Boussaid2019}; stated for VV for $0<\kappa<2$ \cite{Berkolaiko2015} & \raggedright spectrally stable, except weak in-gap quartets in narrow bands of frequency for $0.075\le\kappa\le0.35$, $\omega\le0.05$; none at $\omega=0.0025$ and $0.005$ \tabularnewline
\raggedright $\kappa>2$, $\omega\to m$: linearly unstable & \raggedright proven for the scalar model \cite{Comech2012,CGG2014}; stated for VV \cite{Berkolaiko2015} & \raggedright unstable exactly on $(\omega_c,m)$ \tabularnewline
\raggedright Real eigenvalue where $dQ/d\omega>0$ & \raggedright V--K condition \cite{Vakhitov1973,Berkolaiko2015} & \raggedright no exception; onset at $\omega_c$ to $10^{-6}$ \tabularnewline
\raggedright Onset as $\kappa\to2^+$ & \raggedright $\kappa_c=2$ \cite{Berkolaiko2015} & \raggedright $m-\omega_c=2(\kappa-2)m$, Eq.~\eqref{eq:wck2} \tabularnewline
\raggedright Large $\kappa$ & \raggedright -- & \raggedright $\omega_c=\pi m/(2\kappa^2)$, Eq.~\eqref{eq:wcinf}; $\omega_b\to-0.689158\,m$ \tabularnewline
\raggedright V--K interval at $\kappa=10$ & \raggedright $(0.02,m)$ \cite{ComechPC} & \raggedright $\omega_c=0.0170$ \tabularnewline
\raggedright Real eigenvalue where $E<0$ & \raggedright energy-vanishing condition, proved at $E=0$; numerics at $\kappa=\frac12$, $2$, $3$ \cite{Berkolaiko2015} & \raggedright every scanned point with $E<0$ for $\kappa\le0.75$ and, near $\omega=-m$, for $\kappa=2$ to $5$; none where $E>0$ \tabularnewline
\raggedright $\omega<0$, $\kappa\ne1$ & \raggedright -- & \raggedright complex quartet, box-independent to $L=320$; one at $\kappa=5$, $\omega=-0.7$; growth rate $\to0$ as $\omega\to0^-$ at $\kappa=0.05$, $0.1$ \tabularnewline
\end{tabular}
\end{ruledtabular}
\end{table*}

\paragraph*{Exact, from the closed forms.} The charge and energy on the whole gap, Eqs.~\eqref{eq:hyp} and \eqref{eq:hypneg}; the sign of $dQ/d\omega$ (negative on the whole negative branch, on the whole positive branch for $\kappa\le2$, and on $(0,\omega_c)$ for $\kappa>2$); $\omega_c(\kappa)$ and the slope of Eq.~\eqref{eq:wck2}; the zeros $\omega_E$ of the energy; the maximum of $E/Q$ at $\omega_c$, binding of every wave for $\kappa\le2$, the binding threshold $\kappa=2.504$ at $\omega=0$, and the limit Eq.~\eqref{eq:EQinf}. The coefficient $\pi/2$ of Eq.~\eqref{eq:wcinf} and the limit Eq.~\eqref{eq:wbinf} are obtained from the closed form to 12 and 40 digits, but Eq.~\eqref{eq:wcinf} is not derived analytically.

\paragraph*{Numerical, $\omega>0$.} That the real eigenvalue is present exactly where $dQ/d\omega>0$; the stability of the branch for $\kappa\le2$ and below $\omega_c$ for $2<\kappa\le5$ ($L\le160$); the small-$\kappa$ window; the approach $\lambda/(m-\omega)\to\Lambda$; the $\kappa=2$ runs of Sec.~\ref{sec:collapse}.

\paragraph*{Numerical, $\omega<0$.} That the real eigenvalue is present exactly where $E<0$, at $\kappa\le0.75$ and $2\le\kappa\le5$; the quartet and its box independence ($L\le320$); the dynamics of Sec.~\ref{sec:dynamics}, except the wave at $\kappa=3$, $\omega=0.8$, which is on the positive branch.

\paragraph*{Not addressed or not settled.} Stability in the band $|\kappa-1|\lesssim0.1$ on the negative branch, where the growth rate of the quartet falls below what $L\le640$ resolves; the structure of the small-$\kappa$ bands between the frequencies scanned, and the window for $\kappa<0.075$ and $0.1<\kappa<0.2$ below $\omega=0.05$, which the second scan did not cover; growth rates below $10^{-3}$ near $\omega=0$; the mechanism of the quartet; nonlinear stability, orbital and asymptotic, beyond the evolutions at $\kappa=2$ of Sec.~\ref{sec:dynamics}; moving waves; higher dimensions.

\section{Conclusions}
\label{sec:conclusions}

\paragraph*{The method.} The SLAC derivative on grids with an odd number of sites, with a box-size sweep, gives the linear spectrum of the vector waves without the spurious eigenvalues of other discretizations. Its eigenvalues do not move with the lattice spacing to the digits printed, except near zero close to $\omega=-m$, where the lattice splits the translation mode and the spacing must be reduced until waves centered on a site and on a bond agree; the box-independent quartets keep their values to within $4\times10^{-3}$ from $L=80$ to $320$ while the Krein collisions halve, and the lattice onset of the real instability agrees with the zero of $dQ/d\omega$ from the closed form to $10^{-6}$. Every result of the paper was computed on such grids.

\paragraph*{The positive branch.} For $\omega>0$ the vector model behaves like the scalar model. For $0.05\le\kappa\le2$ the closed form gives $dQ/d\omega<0$ on the whole branch, no wave carries a real unstable eigenvalue, and the waves are spectrally stable at every scanned frequency except at small $\kappa$ and small $\omega$. There, for $0.075\le\kappa\le0.35$ and $\omega\le0.05$, a weak quartet inside the gap, with growth rates below $0.017$, appears in narrow bands of frequency, each with a fixed frequency; at $\kappa=0.075$ and $0.1$ it is absent at $\omega=0.0025$ and $0.005$. The scalar model has a weak instability in the same region, which in its case starts at the lowest frequencies. For $\kappa>2$ the waves carry a single real instability on $(\omega_c(\kappa),m)$, present exactly where $dQ/d\omega>0$. At $\kappa=1$ there is no eigenvalue off the imaginary axis at any scanned frequency.

\paragraph*{The boundary $\omega_c(\kappa)$.} Both of its ends follow from the charge. The real instability opens at the edge of the gap at $\kappa=2$ with slope $2$, seven times faster than in the scalar model, because the relativistic correction to the charge at $\kappa=2$ is seven times smaller, $Q=Q_c[1+\frac18(1-\omega/m)]$. At large $\kappa$ the stable window $(0,\omega_c)$ closes as $\pi m/(2\kappa^2)$ instead of tending to $m/\sqrt2$. It never closes completely.

\paragraph*{Binding, $\omega>0$.} For $\kappa\le2$ every wave is bound, including the unstable waves of the small-$\kappa$ window. For $\kappa>2$, $E/Q$ has its maximum exactly at $\omega_c$, so no bound wave carries the real instability; but $\omega_b$ falls below $\omega_c$ and crosses $\omega=0$ at $\kappa=2.504$, and above that every wave with $\omega\ge0$ is unbound, the stable ones included. Binding excludes the real instability, but it is neither sufficient nor necessary for stability on this branch.

\paragraph*{The critical power.} At $\kappa=2$, charge above the NLS critical value does not lead to collapse. Where the positive branch can carry it, it settles onto a breathing solitary wave; where it cannot, it is radiated away.

\paragraph*{The negative branch.} For $\omega<0$, where $dQ/d\omega<0$ throughout, the waves are unstable in two ways. A real eigenvalue appears where the energy changes sign, at every scanned point with $E<0$ for $\kappa\le0.75$ and close to $\omega=-m$ at $\kappa=2$, $3$, $4$ and $5$, and at none with $E>0$, in agreement with the energy-vanishing condition. A complex quartet, box-independent to $L=320$, is present for $\kappa=0.05$ to $0.6$ and $1.75$ to $5$, at frequencies above $m+|\omega|$ for $\kappa\ge1.5$ and below it for $\kappa<1$. At $\kappa=5$, $\omega=-0.7$ it is the only unstable eigenvalue. Its growth rate increases with $|\omega|$, falls toward zero as $\omega\to0^-$ (at $\kappa=0.05$ and $0.1$), and falls roughly as $|\kappa-1|^3$ toward the integrable point. A wave with $E<0$ moves, under the growth of its unstable mode, with its momentum opposite to its velocity, as the Lorentz transformation of a stationary wave requires; a wave with $E=0$ carries zero energy and momentum in every frame.

\paragraph*{Binding, $\omega<0$.} For $\kappa\le2.504$ every wave on this branch is bound; for larger $\kappa$ the waves with $|\omega|>|\omega_b|$ are bound, with $|\omega_b|\to0.689158\,m$ as $\kappa\to\infty$. Bound and unbound waves carry the quartet alike, so here too binding is neither sufficient nor necessary for stability.

\paragraph*{The massive Thirring point, $\omega<0$.} At $\kappa=1$ the spectrum has no eigenvalue off the imaginary axis on this branch either, as the orbital stability of the massive Thirring solitons requires. It is the only stable case we can establish on the negative branch: within about $|\kappa-1|<0.1$ the quartet's growth rate falls below what boxes up to $L=640$ resolve.

\begin{acknowledgments}
One of us (AK) is grateful to the Indian National Science Academy (INSA) for the award of the INSA Honorary Scientist position at Savitribai Phule Pune University. Two of us (AK and FC) are grateful to A.~Comech and E.~Charalampidis for a number of discussions on several issues related to the linear stability of the nonlinear Dirac equation with scalar--scalar and vector--vector interactions.
\end{acknowledgments}

\paragraph*{Code availability.} The lattice code, an extension of that of Ref.~\cite{JacobsKhare2026cABSstab}, and the notebooks will be deposited on Zenodo \cite{notebookSSVV}.

\appendix
\section{Closed forms of the charge and the energy, and the negative branch}
\label{app:closed}

For $0<\omega<m$ the solitary waves of Eq.~\eqref{eq:L}, their charge and their energy are known \cite{Cooper2010}: the angle obeys
\begin{equation}
\frac{d\theta}{dx}=\kappa\,(m\cos2\theta-\omega),
\label{eq:dtheta}
\end{equation}
the amplitude is given by Eq.~\eqref{eq:R2}, $Q$ and $H_2$ by the integrals \eqref{eq:Q}, and the energy by Eq.~\eqref{eq:E}. We start from these results, derive the closed forms of Eq.~\eqref{eq:hyp}, first for $\omega>0$, and then extend the waves and the closed forms to the negative branch, $-m<\omega<0$. To the best of our knowledge, the expressions for $\omega<0$ have not been reported before.

\paragraph*{Closed forms for $\omega>0$.} Substituting $u=y^2$ in Eq.~\eqref{eq:Q} gives
\begin{equation}
\begin{aligned}
I&=\tfrac12\int_0^1\!du\,u^{-1/2}(1-u)^{1/\kappa-1}(1+\alpha^2u)^{-1/\kappa},\\
K&=\tfrac12\int_0^1\!du\,u^{-1/2}(1-u)^{1/\kappa-1}\\
&\qquad\times\frac{1-\alpha^2u}{(1+\alpha^2u)^{1+1/\kappa}}.
\end{aligned}
\label{eq:Iu}
\end{equation}
In $K$ we write $(1-\alpha^2u)(1+\alpha^2u)^{-1-1/\kappa}=2(1+\alpha^2u)^{-1-1/\kappa}-(1+\alpha^2u)^{-1/\kappa}$. Each term is then Euler's integral,
\begin{equation}
\begin{aligned}
&\int_0^1\!du\,u^{b-1}(1-u)^{c-b-1}(1-xu)^{-a}\\
&\qquad=B(b,c-b)\,{}_2F_1(a,b;c;x),
\end{aligned}
\end{equation}
with $b=\frac12$, $c-b=1/\kappa$, so that $c=\frac12+\frac1\kappa=(\kappa+2)/2\kappa$, and $x=-\alpha^2$:
\begin{equation}
\begin{aligned}
I&=\tfrac12B\big(\tfrac12,\tfrac1\kappa\big)\,{}_2F_1\big(\tfrac1\kappa,\tfrac12;c;-\alpha^2\big),\\
K&=\tfrac12B\big(\tfrac12,\tfrac1\kappa\big)\big[2\,{}_2F_1\big(1+\tfrac1\kappa,\tfrac12;c;-\alpha^2\big)\\
&\qquad-{}_2F_1\big(\tfrac1\kappa,\tfrac12;c;-\alpha^2\big)\big].
\end{aligned}
\label{eq:euler}
\end{equation}
For $\omega>0$ the argument $-\alpha^2$ lies in $(-1,0)$. To bring it to the unit interval we use the Pfaff transformation,
\begin{equation}
{}_2F_1(a,b;c;x)=(1-x)^{-b}\,{}_2F_1\Big(b,c-a;c;\frac{x}{x-1}\Big).
\label{eq:pfaff}
\end{equation}
With $x=-\alpha^2$ and $\alpha^2=(m-\omega)/(m+\omega)$,
\begin{equation}
\begin{aligned}
\frac{x}{x-1}&=\frac{\alpha^2}{1+\alpha^2}=\frac{1-\omega/m}{2}=z,\\
(1-x)^{-1/2}&=\sqrt{\frac{1+\omega/m}{2}}.
\end{aligned}
\end{equation}
In $I$, $a=1/\kappa$ and $c-a=\frac12$:
\begin{equation}
\begin{aligned}
{}_2F_1\big(\tfrac1\kappa,\tfrac12;c;-\alpha^2\big)&=\sqrt{\tfrac{1+\omega/m}{2}}\;{}_2F_1\big(\tfrac12,\tfrac12;c;z\big)\\
&=\sqrt{\tfrac{1+\omega/m}{2}}\,F_+.
\end{aligned}
\end{equation}
In the first term of $K$, $a=1+1/\kappa$ and $c-a=-\frac12$:
\begin{equation}
\begin{aligned}
{}_2F_1\big(1+\tfrac1\kappa,\tfrac12;c;-\alpha^2\big)&=\sqrt{\tfrac{1+\omega/m}{2}}\;{}_2F_1\big(\tfrac12,-\tfrac12;c;z\big)\\
&=\sqrt{\tfrac{1+\omega/m}{2}}\,F_-.
\end{aligned}
\end{equation}
Inserted in Eq.~\eqref{eq:euler}, these give Eq.~\eqref{eq:hyp}. The transformed form is the one we use throughout: its argument $z$ lies in $(0,\frac12)$ for $\omega>0$, where the series converge fast, the beta function and $\mathcal C$ drop out of $H_2/Q=2F_-/F_+-1$, and Eq.~\eqref{eq:EQhyp} for $E/Q$, from which $\omega_b$ is computed, follows directly.

\paragraph*{Signs for $\omega>0$.} Here $0<\alpha<1$, so the factor $1-\alpha^2u$ in the integrand of $K$, Eq.~\eqref{eq:Iu}, is positive, and $H_2>0$, as is $Q$. The energy is positive as well, but this does not follow from $H_2>0$ alone, since for $\kappa>1$ the term $(1-\kappa)\,\omega Q$ in Eq.~\eqref{eq:E} is negative. It follows from writing Eq.~\eqref{eq:E} as
\begin{equation}
E=\kappa\,(mH_2-\omega Q)+\omega Q,\qquad mH_2-\omega Q=\int dx\,\mathcal L_I>0,
\label{eq:Esplit}
\end{equation}
a sum of two positive terms for every $\kappa$ when $\omega>0$.

\paragraph*{The angle and the amplitude for $\omega<0$.} We write $\omega=-|\omega|$ throughout. Equation~\eqref{eq:dtheta} follows from $T^{11}=0$, which gives $\mathcal L_I=m\bar\psi\psi-\omega\psi^\dagger\psi$, and from the field equation, which gives $\bar\psi\,i\gamma^1\partial_1\psi=-\kappa\mathcal L_I$; neither step uses the sign of $\omega$, so it holds on the negative branch as well. With $t=\tan\theta$ it becomes $dt/[(m+|\omega|)-(m-|\omega|)t^2]=\kappa\,dx$. Both coefficients are positive, so the solution with $\theta(0)=0$ is $t=\hat\alpha\tanh(\kappa\beta x)$, with $\beta=\sqrt{m^2-\omega^2}$ and $\hat\alpha$ of Eq.~\eqref{eq:alphahat}: Eq.~\eqref{eq:theta} with $\alpha$ replaced by $\hat\alpha>1$. The angle therefore passes $\pi/4$ on its way to $\arctan\hat\alpha$, and $\cos2\theta$, and with it the scalar density $\bar\psi\psi$, changes sign in the tails. Explicitly,
\begin{equation}
\begin{aligned}
m\cos2\theta+|\omega|&=\frac{\beta^2}{m\cosh(2\kappa\beta x)-|\omega|},\\
\cos2\theta&=\frac{m-|\omega|\cosh(2\kappa\beta x)}{m\cosh(2\kappa\beta x)-|\omega|},
\end{aligned}
\label{eq:cos2t}
\end{equation}
which are the forms of Eq.~\eqref{eq:neg}; the denominator $m\cosh(2\kappa\beta x)-|\omega|$ is positive everywhere. The amplitude follows from Eq.~\eqref{eq:R2},
\begin{equation}
R^{2\kappa}=\frac{(\kappa+1)\beta^2}{g^2[m\cosh(2\kappa\beta x)-|\omega|]}=\frac{(\kappa+1)(m+|\omega|)(1-y^2)}{g^2(1+\hat\alpha^2y^2)},
\label{eq:R2y}
\end{equation}
with $y=\tanh(\kappa\beta x)$, and the integrals \eqref{eq:Q} keep their form, with $\alpha$ replaced by $\hat\alpha$.

\paragraph*{Closed forms for $\omega<0$.} For $\omega=-|\omega|$ we replace $\alpha$ by $\hat\alpha$ of Eq.~\eqref{eq:alphahat}. The steps from Eq.~\eqref{eq:Iu} to Eq.~\eqref{eq:euler} do not use the sign of $\omega$, and give
\begin{equation}
\begin{aligned}
I&=\tfrac12B\big(\tfrac12,\tfrac1\kappa\big)\,{}_2F_1\big(\tfrac1\kappa,\tfrac12;c;-\hat\alpha^2\big),\\
K&=\tfrac12B\big(\tfrac12,\tfrac1\kappa\big)\big[2\,{}_2F_1\big(1+\tfrac1\kappa,\tfrac12;c;-\hat\alpha^2\big)\\
&\qquad-{}_2F_1\big(\tfrac1\kappa,\tfrac12;c;-\hat\alpha^2\big)\big],
\end{aligned}
\label{eq:eulerneg}
\end{equation}
with $Q=\mathcal C I$, $H_2=\mathcal C K$ and $\mathcal C=\frac{2}{\kappa\beta}[(\kappa+1)(m+|\omega|)/g^2]^{1/\kappa}$. The argument is now $-\hat\alpha^2<-1$: Euler's integral still holds there, since it holds for every argument off $[1,\infty)$, but the hypergeometric series at $-\hat\alpha^2$ do not converge. The Pfaff transformation, Eq.~\eqref{eq:pfaff}, maps $-\hat\alpha^2$ to
\begin{equation}
\begin{aligned}
\frac{\hat\alpha^2}{1+\hat\alpha^2}&=\frac{m+|\omega|}{2m}\in\big(\tfrac12,1\big),\\
(1+\hat\alpha^2)^{-1/2}&=\sqrt{\frac{m-|\omega|}{2m}},
\end{aligned}
\end{equation}
where the series converge, and the same two steps as for $\omega>0$ give Eq.~\eqref{eq:hypneg}, with $z_1=\hat\alpha^2/(1+\hat\alpha^2)$, with $E=\kappa\,mH_2-(1-\kappa)\,|\omega|\,Q$, and Eq.~\eqref{eq:EQneg} for $E/Q$. They are the continuation of Eq.~\eqref{eq:hyp} to $\omega<0$.

\paragraph*{Energy on the negative branch.} By the same two relations the energy density is $\kappa\mathcal L_I+\omega\psi^\dagger\psi$, so that $E=\kappa\,mH_2+(1-\kappa)\,\omega Q$ holds for either sign of $\omega$, and $dE/d\omega=\omega\,dQ/d\omega$ along the whole family. For $\omega<0$, Eq.~\eqref{eq:Esplit} reads $E=\kappa\int dx\,\mathcal L_I-|\omega|\,Q$, a difference of two positive terms, and $E$ has no definite sign. Nor has $H_2$: $\cos2\theta<0$ in the tails, and $H_2<0$ at large $|\omega|$ for larger $\kappa$ (at $\kappa=2$, $\omega=-0.9$; at $\kappa=5$, already at $\omega=-0.5$), while $mH_2+|\omega|Q=\int dx\,\mathcal L_I$ stays positive. The energy vanishes at $\omega_E(\kappa)$, which exists for every $\kappa\ne1$ (Sec.~\ref{sec:modelneg}, Fig.~\ref{fig:omegaE}); $E>0$ for $\omega_E<\omega<0$ and $E<0$ for $-m<\omega<\omega_E$. Since $Q>0$, $E/Q$ has the sign of $E$.

\paragraph*{Check at $\kappa=1$.} At $\kappa=1$, $c=\frac32$ and ${}_2F_1(\frac12,\frac12;\frac32;z)=\arcsin\sqrt z/\sqrt z$, so that, with $m=g=1$, $Q=4\arcsin\sqrt{(1-\omega)/2}=2\arccos\omega=4\arctan\alpha$, and the energy is $E=2\beta$: the massive Thirring values, on both branches.

\bibliography{vv_stability}

\end{document}